\documentclass[manuscript,twocolumn]{aastex701}

\usepackage{subcaption}
\usepackage{threeparttable}
\usepackage{graphicx}
\usepackage{xcolor}
\usepackage{hyperref}
\usepackage{textcomp}
\usepackage{CJKutf8}
\newcommand{\RZchinesename}{{\begin{CJK}{UTF8}{gbsn}(张睿之)\end{CJK}}}

\usepackage{txfonts}

\def\kms{\,$\mathrm{km\, s^{-1}}$}
\newcommand{\ferre}{{\tt FER\reflectbox{R}E}~}
\renewcommand{\thefootnote}{\roman{footnote}}
\usepackage{color,soul}
\usepackage{booktabs}
\definecolor{lightblue}{rgb}{.70,.95,1}
\sethlcolor{lightblue} 

\usepackage{adjustbox}
\usepackage{placeins}
\usepackage{textcomp} 

\begin{document}

\title{DESI\,1917: A Stellar Messenger from the Early Universe}

\author[orcid=0000-0001-5200-3973]{D. Aguado}
 \altaffiliation{This paper is a DESI Collaboration publication.}      \affiliation{Instituto de Astrof\'{\i}sica de Canarias,
            V\'{\i}a L\'actea, 38205 La Laguna, Tenerife, Spain\\}
\affiliation{Universidad de La Laguna, Departamento de Astrof\'{\i}sica, 
             38206 La Laguna, Tenerife, Spain \\}
\email[show]{david.aguado@iac.es}

\author[orcid=0000-0002-0084-572X]{C. Allende Prieto}
\affiliation{Instituto de Astrof\'{\i}sica de Canarias,
            V\'{\i}a L\'actea, 38205 La Laguna, Tenerife, Spain\\}
\affiliation{Universidad de La Laguna, Departamento de Astrof\'{\i}sica, 
             38206 La Laguna, Tenerife, Spain \\}
\email[show]{callende@iac.es}  

  \author[orcid=0000-0003-2644-135X]{S. E. Koposov}          
\affiliation{Institute for Astronomy, University of Edinburgh, Royal Observatory, Blackford Hill, Edinburgh EH9 3HJ, UK}
\affiliation{Institute of Astronomy, University of Cambridge, Madingley Road, Cambridge CB3 0HA, UK}
\email[]{}

\author[0000-0003-3767-7085]{R. Rebolo}
\affiliation{Instituto de Astrof\'{\i}sica de Canarias,
              V\'{\i}a L\'actea, 38205 La Laguna, Tenerife, Spain\\}
 \affiliation{Universidad de La Laguna, Departamento de Astrof\'{\i}sica, 
             38206 La Laguna, Tenerife, Spain \\}             
\affiliation{Consejo Superior de Investigaciones Cient\'{\i}ficas, 28006 Madrid, Spain\\}
\email[]{}  

\author[0000-0002-2446-8332]{M. E. Heiger}
\affiliation{David A. Dunlap Department of Astronomy \& Astrophysics, University of Toronto, 50 Saint George Street, Toronto, ON M5S 3H4, Canada}
\affiliation{Dunlap Institute for Astronomy \& Astrophysics, University of Toronto, 50 Saint George Street, Toronto, ON M5S 3H4, Canada}
\affiliation{Data Sciences Institute, University of Toronto, 17th Floor, Ontario Power Building, 700 University Avenue, Toronto, ON M5G 1Z5, Canada}
\email[]{}

\author[0009-0008-1319-1084]{R. Zhang\RZchinesename}
\affiliation{Instituto de Astrof\'{\i}sica de Canarias,
            V\'{\i}a L\'actea, 38205 La Laguna, Tenerife, Spain\\}
\affiliation{Universidad de La Laguna, Departamento de Astrof\'{\i}sica, 
             38206 La Laguna, Tenerife, Spain \\}
\email[]{}  

\author[orcid=0000-0002-0264-7356]{J. I. Gonz\'alez Hern\'andez}
\affiliation{Instituto de Astrof\'{\i}sica de Canarias,
            V\'{\i}a L\'actea, 38205 La Laguna, Tenerife, Spain\\}
\affiliation{Universidad de La Laguna, Departamento de Astrof\'{\i}sica, 
             38206 La Laguna, Tenerife, Spain \\}
\email[]{}  

\author[0000-0002-0038-9584]{V. Belokurov}
\affiliation{Institute of Astronomy, University of Cambridge, Madingley Road, Cambridge CB3 0HA, UK}
\email[]{}

\author[0009-0001-6677-360X]{A. Ruiz del Pozo}
\affiliation{Instituto de Astrof\'{\i}sica de Canarias,
            V\'{\i}a L\'actea, 38205 La Laguna, Tenerife, Spain\\}
\affiliation{Universidad de La Laguna, Departamento de Astrof\'{\i}sica, 
             38206 La Laguna, Tenerife, Spain \\}
\email[]{}

\author[0000-0002-0740-1507]{L. Beraldo e Silva}
\affiliation{Observat\'orio Nacional, Rua General Jos\'e Cristino 77, S\~ao Crist\'ov\~ao, Rio de Janeiro, RJ 20921-400, Brazil}
\email[]{}

\author[0000-0002-5758-150X]{J. R. Najita}
\affiliation{NSF's NOIRLab, 950 N. Cherry Avenue, Tucson, AZ 85719, USA}
\email[]{}

\author[0000-0001-6476-0576]{K. Cunha}
\affiliation{Steward Observatory, University of Arizona, Tucson, AZ 85721, USA}
\affiliation{Observat\'orio Nacional, Rua General Jos\'e Cristino 77, Rio de Janeiro, RJ 20921-400, Brazil}
\email[]{}

\author[0000-0002-6523-9536]{A. J. Burgasser}
\affiliation{Department of Astronomy and Astrophysics, University of California San Diego, La Jolla, CA 92093, USA}
\email[]{}

\author[0000-0002-9110-6163]{T. S. Li}
\affiliation{Department of Astronomy and Astrophysics, University of Toronto, 50 St. George Street, Toronto, ON M5S 3H4, Canada}
\affiliation{Dunlap Institute for Astronomy and Astrophysics, University of Toronto, 50 St. George Street, Toronto, ON M5S 3H4, Canada}
\email[]{}

\author[0000-0002-8504-8470]{R. Ezzeddine}
\affiliation{Department of Astronomy, University of Florida, Gainesville, FL 32611, USA}
\email[]{}

\author[0000-0002-7667-0081]{R. G. Carlberg}
\affiliation{Department of Astronomy and Astrophysics, University of Toronto, 50 St. George Street, Toronto, ON M5S 3H4, Canada}
\email[]{}

\author[0000-0002-6257-2341]{M. Valluri}
\affiliation{Department of Astronomy and Astrophysics, University of Michigan, Ann Arbor, MI 48109, USA}
\email[]{}

\author[0000-0003-0822-452X]{J.~Aguilar}
\affiliation{Lawrence Berkeley National Laboratory, 1 Cyclotron Road, Berkeley, CA 94720, USA}
\email[]{}

\author[0000-0001-6098-7247]{S.~Ahlen}
\affiliation{Department of Physics, Boston University, 590 Commonwealth Avenue, Boston, MA 02215 USA}
\email[]{}

\author[0000-0003-0467-5438]{F.~Beutler}
\affiliation{Institute for Astronomy, University of Edinburgh, Royal Observatory, Blackford Hill, Edinburgh EH9 3HJ, UK}
\email[]{}

\author[0000-0001-9712-0006]{D.~Bianchi}
\affiliation{Dipartimento di Fisica ``Aldo Pontremoli'', Universit\`a degli Studi di Milano, Via Celoria 16, I-20133 Milano, Italy}
\affiliation{INAF-Osservatorio Astronomico di Brera, Via Brera 28, 20122 Milano, Italy}
\email[]{}

\author[0000-0002-8458-5047]{D.~Brooks}
\affiliation{Department of Physics \& Astronomy, University College London, Gower Street, London, WC1E 6BT, UK}
\email[]{}

\author[0000-0003-1398-5542]{R.~Canning}
\affiliation{Institute of Cosmology and Gravitation, University of Portsmouth, Dennis Sciama Building, Portsmouth, PO1 3FX, UK}
\email[]{}

\author[0000-0003-3044-5150]{A.~Carnero Rosell}
\affiliation{Departamento de Astrof\'{\i}sica, Universidad de La Laguna (ULL), E-38206, La Laguna, Tenerife, Spain}
\affiliation{Instituto de Astrof\'{\i}sica de Canarias, C/ V\'{\i}a L\'{a}ctea, s/n, E-38205 La Laguna, Tenerife, Spain}
\email[]{}

\author[0000-0001-7316-4573]{F.~J.~Castander}
\affiliation{Institut d'Estudis Espacials de Catalunya (IEEC), c/ Esteve Terradas 1, Edifici RDIT, Campus PMT-UPC, 08860 Castelldefels, Spain}
\affiliation{Institute of Space Sciences, ICE-CSIC, Campus UAB, Carrer de Can Magrans s/n, 08913 Bellaterra, Barcelona, Spain}
\email[]{}

\author[0000-0002-5024-6987]{T.~Claybaugh}
\affiliation{Lawrence Berkeley National Laboratory, 1 Cyclotron Road, Berkeley, CA 94720, USA}
\email[]{}

\author[0000-0001-8274-158X]{A.~P.~Cooper}
\affiliation{Institute of Astronomy and Department of Physics, National Tsing Hua University, 101 Kuang-Fu Rd. Sec. 2, Hsinchu 30013, Taiwan}
\email[]{}

\author[0000-0002-2169-0595]{A.~Cuceu}
\affiliation{Lawrence Berkeley National Laboratory, 1 Cyclotron Road, Berkeley, CA 94720, USA}
\email[]{}

\author[0000-0002-1769-1640]{A.~de la Macorra}
\affiliation{Instituto de F\'{\i}sica, Universidad Nacional Aut\'{o}noma de M\'{e}xico,  Circuito de la Investigaci\'{o}n Cient\'{\i}fica, Ciudad Universitaria, Cd. de M\'{e}xico  C.~P.~04510,  M\'{e}xico}
\email[]{}

\author[0000-0002-6397-4457]{P.~Doel}
\affiliation{Department of Physics \& Astronomy, University College London, Gower Street, London, WC1E 6BT, UK}
\email[]{}

\author[0000-0002-2890-3725]{J.~E.~Forero-Romero}
\affiliation{Departamento de F\'isica, Universidad de los Andes, Cra. 1 No. 18A-10, Edificio Ip, CP 111711, Bogot\'a, Colombia}
\affiliation{Observatorio Astron\'omico, Universidad de los Andes, Cra. 1 No. 18A-10, Edificio H, CP 111711 Bogot\'a, Colombia}
\email[]{}

\author[0000-0001-9632-0815]{E.~Gaztañaga}
\affiliation{Institut d'Estudis Espacials de Catalunya (IEEC), c/ Esteve Terradas 1, Edifici RDIT, Campus PMT-UPC, 08860 Castelldefels, Spain}
\affiliation{Institute of Cosmology and Gravitation, University of Portsmouth, Dennis Sciama Building, Portsmouth, PO1 3FX, UK}
\affiliation{Institute of Space Sciences, ICE-CSIC, Campus UAB, Carrer de Can Magrans s/n, 08913 Bellaterra, Barcelona, Spain}
\email[]{}

\author[0000-0003-3142-233X]{Satya~{Gontcho A Gontcho}}
\affiliation{University of Virginia, Department of Astronomy, Charlottesville, VA 22904, USA}
\email[]{}

\author[0000-0003-0825-0517]{G.~Gutierrez}
\affiliation{Fermi National Accelerator Laboratory, PO Box 500, Batavia, IL 60510, USA}
\email[]{}

\author[0000-0002-6550-2023]{K.~Honscheid}
\affiliation{Center for Cosmology and AstroParticle Physics, The Ohio State University, 191 West Woodruff Avenue, Columbus, OH 43210, USA}
\affiliation{Department of Physics, The Ohio State University, 191 West Woodruff Avenue, Columbus, OH 43210, USA}
\affiliation{The Ohio State University, Columbus, 43210 OH, USA}
\email[]{}

\author[0000-0002-6024-466X]{M.~Ishak}
\affiliation{Department of Physics, The University of Texas at Dallas, 800 W. Campbell Rd., Richardson, TX 75080, USA}
\email[]{}

\author[0000-0002-0000-2394]{S.~Juneau}
\affiliation{NSF NOIRLab, 950 N. Cherry Ave., Tucson, AZ 85719, USA}
\email[]{}

\author[0000-0001-6356-7424]{A.~Kremin}
\affiliation{Lawrence Berkeley National Laboratory, 1 Cyclotron Road, Berkeley, CA 94720, USA}
\email[]{}

\author[0000-0003-1838-8528]{M.~Landriau}
\affiliation{Lawrence Berkeley National Laboratory, 1 Cyclotron Road, Berkeley, CA 94720, USA}
\email[]{}

\author[0000-0001-7178-8868]{L.~Le~Guillou}
\affiliation{Sorbonne Universit\'{e}, CNRS/IN2P3, Laboratoire de Physique Nucl\'{e}aire et de Hautes Energies (LPNHE), FR-75005 Paris, France}
\email[]{}

\author[0000-0003-4962-8934]{M.~Manera}
\affiliation{Departament de F\'{i}sica, Serra H\'{u}nter, Universitat Aut\`{o}noma de Barcelona, 08193 Bellaterra (Barcelona), Spain}
\affiliation{Institut de F\'{i}sica d’Altes Energies (IFAE), The Barcelona Institute of Science and Technology, Edifici Cn, Campus UAB, 08193, Bellaterra (Barcelona), Spain}
\email[]{}

\author[0000-0002-6610-4836]{R.~Miquel}
\affiliation{Instituci\'{o} Catalana de Recerca i Estudis Avan\c{c}ats, Passeig de Llu\'{\i}s Companys, 23, 08010 Barcelona, Spain}
\affiliation{Institut de F\'{i}sica d’Altes Energies (IFAE), The Barcelona Institute of Science and Technology, Edifici Cn, Campus UAB, 08193, Bellaterra (Barcelona), Spain}
\email[]{}

\author[0000-0002-2733-4559]{J.~Moustakas}
\affiliation{Department of Physics and Astronomy, Siena University, 515 Loudon Road, Loudonville, NY 12211, USA}
\email[]{}

\author[]{A.~D.~Myers}
\affiliation{Department of Physics \& Astronomy, University  of Wyoming, 1000 E. University, Dept.~3905, Laramie, WY 82071, USA}
\email[]{}

\author[0000-0001-9070-3102]{S.~Nadathur}
\affiliation{Institute of Cosmology and Gravitation, University of Portsmouth, Dennis Sciama Building, Portsmouth, PO1 3FX, UK}
\email[]{}

\author[0000-0002-3397-3998]{H.~E.~Noriega}
\affiliation{Department of Physics, University of Michigan, 450 Church Street, Ann Arbor, MI 48109, USA}
\affiliation{Leinweber Center for Theoretical Physics, University of Michigan, 450 Church Street, Ann Arbor, Michigan 48109-1040, USA}
\email[]{}

\author[0000-0002-4637-2868]{E.~Paillas}
\affiliation{Instituto de Estudios Astrof\'isicos, Facultad de Ingenier\'ia y Ciencias, Universidad Diego Portales, Av. Ej\'ercito Libertador 441, Santiago, Chile}
\email[]{}

\author[0000-0001-6979-0125]{I.~P\'erez-R\`afols}
\affiliation{Departament de F\'isica, EEBE, Universitat Polit\`ecnica de Catalunya, c/Eduard Maristany 10, 08930 Barcelona, Spain}
\email[]{}

\author[0000-0001-7145-8674]{F.~Prada}
\affiliation{Instituto de Astrof\'{i}sica de Andaluc\'{i}a (CSIC), Glorieta de la Astronom\'{i}a, s/n, E-18008 Granada, Spain}
\email[]{}

\author[0000-0002-3500-6635]{C.~Ravoux}
\affiliation{Universit\'{e} Clermont-Auvergne, CNRS, LPCA, 63000 Clermont-Ferrand, France}
\email[]{}

\author[]{G.~Rossi}
\affiliation{Department of Physics and Astronomy, Sejong University, 209 Neungdong-ro, Gwangjin-gu, Seoul 05006, Republic of Korea}
\email[]{}

\author[0000-0002-9646-8198]{E.~Sanchez}
\affiliation{CIEMAT, Avenida Complutense 40, E-28040 Madrid, Spain}
\email[]{}

\author[0000-0002-0408-5633]{C.~Saulder}
\affiliation{Max Planck Institute for Extraterrestrial Physics, Gie\ss enbachstra\ss e 1, 85748 Garching, Germany}
\email[]{}

\author[0000-0002-5042-5088]{D.~Schlegel}
\affiliation{Lawrence Berkeley National Laboratory, 1 Cyclotron Road, Berkeley, CA 94720, USA}
\email[]{}

\author[0000-0001-9504-2059]{M.~Schubnell}
\affiliation{Department of Physics, University of Michigan, 450 Church Street, Ann Arbor, MI 48109, USA}
\affiliation{University of Michigan, 500 S. State Street, Ann Arbor, MI 48109, USA}
\email[]{}

\author[0000-0002-6588-3508]{H.~Seo}
\affiliation{Department of Physics \& Astronomy, Ohio University, 139 University Terrace, Athens, OH 45701, USA}
\email[]{}

\author[0000-0003-3449-8583]{R.~Sharples}
\affiliation{Centre for Advanced Instrumentation, Department of Physics, Durham University, South Road, Durham DH1 3LE, UK}
\affiliation{Institute for Computational Cosmology, Department of Physics, Durham University, South Road, Durham DH1 3LE, UK}
\email[]{}

\author[0000-0002-2949-2155]{M.~Siudek}
\affiliation{Institute of Space Sciences, ICE-CSIC, Campus UAB, Carrer de Can Magrans s/n, 08913 Bellaterra, Barcelona, Spain}
\affiliation{Instituto de Astrof\'{\i}sica de Canarias, C/ V\'{\i}a L\'{a}ctea, s/n, E-38205 La Laguna, Tenerife, Spain}
\email[]{}

\author[0000-0003-1704-0781]{G.~Tarl\'{e}}
\affiliation{University of Michigan, 500 S. State Street, Ann Arbor, MI 48109, USA}
\email[]{}

\author[0009-0001-2732-8431]{R.~Vaisakh}
\affiliation{Department of Physics, Southern Methodist University, 3215 Daniel Avenue, Dallas, TX 75275, USA}
\email[]{}

\author[]{B.~A.~Weaver}
\affiliation{NSF NOIRLab, 950 N. Cherry Ave., Tucson, AZ 85719, USA}
\email[]{}  

\begin{abstract}

{We report the discovery of an iron-poor star, 
\object{DESI\,1917}, 
observed with the Dark Energy Spectroscopic Instrument (DESI) and characterized through follow-up spectroscopy with GTC and VLT. No iron lines are detected in the spectrum, and our analysis leads to $\mathrm{[Fe/H]}<-5.6$, placing it in a largely unexplored metallicity regime for unevolved stars. The star exhibits some of the most extreme CNO enhancements ever reported  ($\mathrm{[C/Fe]}>+5.00$, $\mathrm{[N/Fe]}>+5.37$, and $\mathrm{[O/Fe]}>+4.83$), consistent with enrichment by faint Population~III supernovae. However, its extraordinary neutron-capture enhancement ($\mathrm{[Sr/Fe]}>+2.56$, $\mathrm{[Ba/Fe]}>+3.21$, and $\mathrm{[Ba/Sr]}=+0.65$) is unprecedented at such low iron abundance and cannot be reproduced by these models alone. Although $s$- and $r$-process origins cannot be excluded, an additional $i$-process contribution provides a promising explanation. Models combining faint Population~III supernova enrichment with neutron-capture nucleosynthesis favor progenitor masses of $\sim22$--$50\,M_\odot$.
 This enrichment could result from proton ingestion in a massive Population~III progenitor that polluted the natal gas, or from mass transfer by a massive AGB companion. Furthermore, its orbit is consistent with the ancient in-situ Galactic population associated with \textit{Aurora}, suggesting that \object{DESI\,1917} may preserve an exceptional chemical record of the earliest stages of the Milky Way formation.}
\end{abstract}

\section{INTRODUCTION}\label{sec:introduction}

The first generations of stars preserve the chemical signatures of the primordial gas from which they formed, probing early Galactic enrichment. Identifying these stars remains challenging, requiring large-scale photometric cartography \citep[e.g., \textit{Pristine} or \textit{SkyMapper};][]{starkenburg17_pristine, casa19} and spectroscopic surveys such as WEAVE \citep{jin24}, 4MOST \citep{dejon19}, and the Dark Energy Spectroscopic Instrument \citep[DESI;][]{desi16b,DESI_must2,DESI_must3, DESI_must4}. Their abundance patterns constrain the properties of the first supernovae and the nucleosynthetic channels responsible for early chemical enrichment.

Among these channels, the origin of neutron-capture ($n$-capture) elements at the lowest metallicities remains an open question. The main slow ($s$-) process in low-mass AGB stars is well understood \citep{gallino06}, but its contribution to the earliest stellar generations is limited by the long evolutionary timescales of its progenitors. Conversely, the rapid ($r$-) process, associated with magneto-rotational supernovae or binary mergers \citep{Wehmeyer15, abbott17}, remains poorly constrained in the ultra-metal-poor regime. The intermediate ($i$-) process \citep{cowan77,hampel16}, operating at neutron densities of $n_n \sim 10^{11}$--$10^{15}$~cm$^{-3}$, may arise from proton-ingestion episodes, as explored in extremely metal-poor  stellar models \citep{campbell08}. Potential early enrichment sites include super-AGB stars \citep{jones16} and massive Pop~III stars \citep{banerjee18, clarkson18}. However, unambiguous observational signatures of these mechanisms at the lowest metallicities remain to be established.

Stars at $\mathrm{[Fe/H]} < -3.5$ are predominantly carbon-enhanced metal-poor (CEMP) stars with no $n$-capture enrichment; these classic CEMP-{no} stars are assumed to reflect their natal clouds without companion mass transfer. At higher metallicities, other CEMP subclasses show strong $n$-capture enhancements, including CEMP-s and CEMP-r/s stars, the latter proposed as possible $i$-process products \citep{hampel16}. However, two recent findings challenge this picture. First, \citet{arentsen19, boni20, aguado22} confirmed that \object{HE\,0107$-$5240} ($\mathrm{[Fe/H]}\sim-5.56$) is a binary, albeit without mass transfer given its low $^{13}\mathrm{C}$ content. Second, \citet{molaro23} found high Sr and Ba abundances in \object{HE\,1327$-$2326} ($\mathrm{[Fe/H]}\sim-5.60$), previously considered not Ba-enriched, making its CEMP-{no} classification uncertain.

We report the discovery of DESI\,1917, {a primitive star
with [Fe/H] $< -5.6$}, combining extreme CNO
enhancement with unprecedented neutron-capture
enrichment at such low metallicity.

\section{Observations and Data Reduction} \label{sec:observations}
\subsection{Discovery and Low-Resolution Spectroscopy}

\begin{figure*}[t]
\centering
\includegraphics[width=0.9\textwidth]{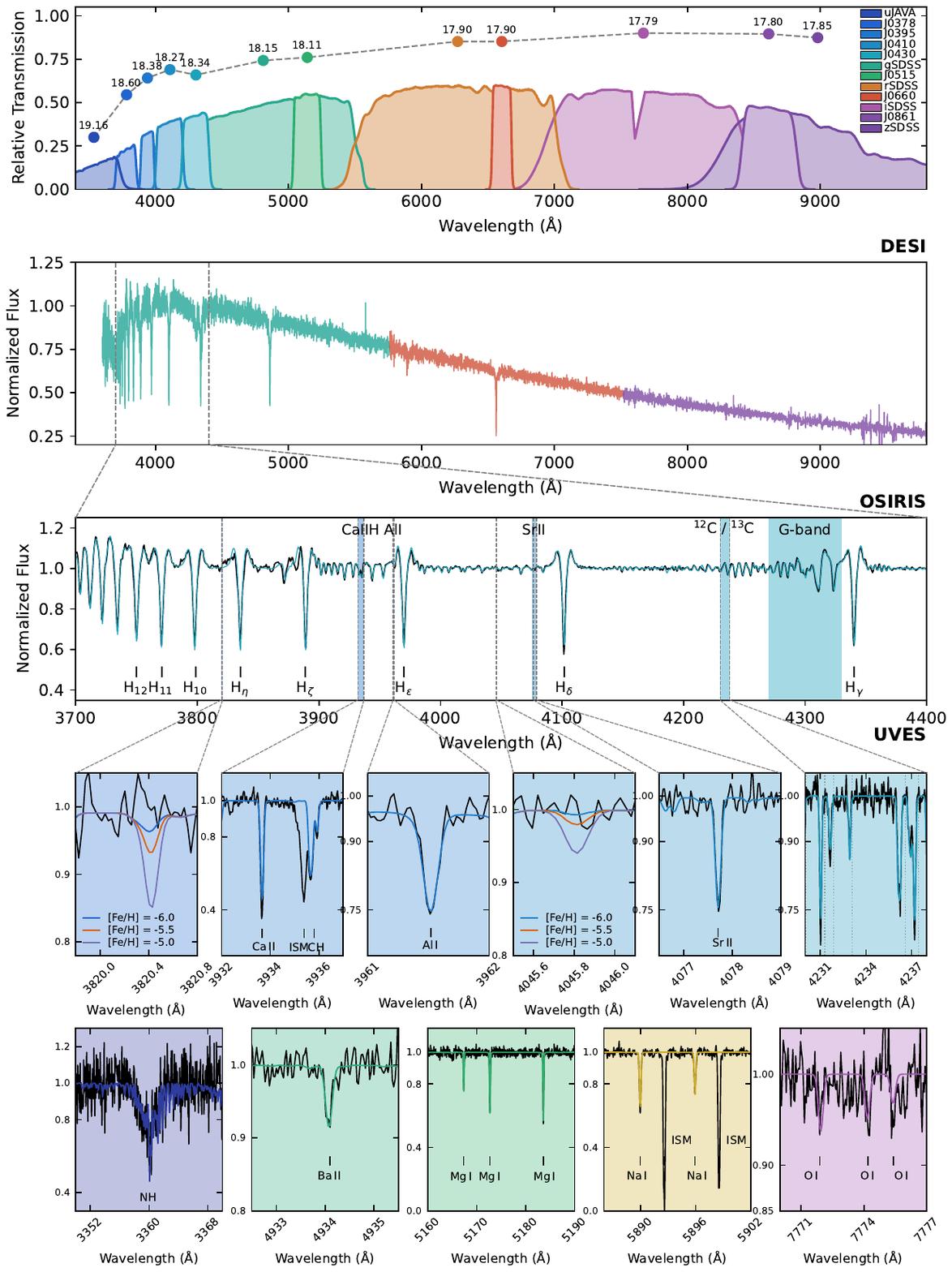}
\caption{Photometric and spectroscopic data for DESI\,1917. From top to bottom, the first three panels show the J-PLUS filters and photometry, the low-resolution DESI$_{dark}$ spectrum, and the OSIRIS spectrum, with the latter compared to its best-fitting synthetic spectrum (cyan). The bottom panels show selected UVES regions used for the abundance analysis and the adopted {\tt synple} synthetic spectrum based on an {\tt ATLAS9} model atmosphere. For Fe\,{\sc i} 4045\,\AA, models with [Fe/H] = $-5.5$ and $-5.0$ are also shown. The spectra reveal the extreme iron deficiency of DESI\,1917, together with strong CNO and detectable neutron-capture features, particularly Sr and Ba.}
\label{fig:general}
\end{figure*}

DESI is a highly multiplexed spectroscopic facility on the Mayall 4-m telescope at Kitt Peak National Observatory. DESI\,1917 ($\mathrm{RA} = 01^{\mathrm{h}}56^{\mathrm{m}}03.3^{\mathrm{s}},\, \mathrm{Dec} = +07^{\circ}16'50''$) was observed as a flux calibrator in the DESI Dark ($\mathrm{S/N} \sim 40$ at $5000\,\text{\AA}$) and Bright ($\mathrm{S/N} \sim 25$) programs (2021--2023) and released in DR1 \citep{DESI_must6, DESI_must7, desi_2024_vii,  DESI_Y1}. Identified as an EMP candidate following \citet{allende23}, it was confirmed with GTC/OSIRIS low-resolution spectroscopy \citep{cepa2000} under Large Program GTC1-24GLP (2023--2024). We used the R2500U grism ($1\farcs0$ slit, $2\times2$ binning), covering $3440$--$4610$\,\AA\ at $R \approx 2400$. Standard \texttt{IRAF} (\texttt{onedspec}) reduction included bias subtraction, flat-fielding, HgAr/Ne/Xe-arc wavelength calibration, and barycentric velocity correction. The co-added OSIRIS spectrum of nine 1600\,s exposures reached $\mathrm{S/N} \sim 200$\,pixel$^{-1}$. The DESI and OSIRIS spectra are shown in Fig.~\ref{fig:general}.

\subsection{High-Resolution Spectroscopy}
High-resolution follow-up was obtained in late 2024 using the Ultraviolet and Visual Echelle Spectrograph \citep[UVES;][]{dek00} under program 114.27KE.001 in dark conditions ($1\farcs4$ slit, $2\times2$ binning). Observations used dichroic settings Dichroic \#1 (\textit{346+580}; $14 \times 3009$\,s) and Dichroic \#2 (\textit{437+760}; $7 \times 3009$\,s), covering 3300--9400\,\AA\, continuously. Seeing ranged from $0\farcs4$ to $1\farcs1$ (mean $0\farcs69\pm0\farcs16$), below the slit width. Telluric lines and ThAr spectra yielded $R_{\rm eff}\approx35,000$ in the red arm. We adopt $R=35,000$, decreasing to $\sim33,000$ near 3900\,\AA. UVES data were reduced with the ESO \texttt{REFLEX} pipeline. All spectra were barycentric-corrected, co-added, and normalized. The final combined spectrum achieved S/N values per $0.018\,\mathrm{\AA}$ pixel of $\sim 10$, 40, 60, 80, and 45 at 3350, 3900, 5100, 6600, and 8000\,\AA\, respectively.

\section{Analysis} \label{sec:analysis}
\subsection{DESI Selection and Initial Parameters}
The DESI spectroscopic data were processed using two pipelines: \texttt{RVSPECFIT} (\texttt{RVS}) and Stellar Parameters (\texttt{SP}) \citep{DESI_must5,koposov24, koposov26}. The \texttt{RVS} pipeline uses synthetic spectra from the PHOENIX library \citep{husser13}, while in DR1 the \texttt{SP} pipeline uses \ferre\footnote{\url{http://github.com/callendeprieto/ferre}} \citep{alle06} with synthetic spectra based on Kurucz ATLAS9 \citep{kur05} model atmospheres to determine fundamental atmospheric parameters ($T_{\mathrm{eff}}$, $\log g$, $\mathrm{[Fe/H]}$, and $[\alpha/\mathrm{Fe}]$) via $\chi^2$ minimization.
In the Bright and Dark program spectra ($S/N = 19$ and $30$, respectively), \texttt{RVS} yielded consistent parameters ($T_{\mathrm{eff}} \approx 6580$\,K, $\log g \approx 4.8$, $\mathrm{[Fe/H]} \approx -4.0$), with $\mathrm{[Fe/H]}$ limited by the lower edge of the PHOENIX grid\footnote{The updated \texttt{RVJ} pipeline, built on \texttt{RVS}, uses \texttt{Korg}-based synthetic spectra \citep{wheeler23} interpolated with a fully connected neural network. With C free and a grid extending to $\mathrm{[Fe/H]}=-5.0$, it yielded $T_{\mathrm{eff}}=6374$\,K, $\log g=3.65$, $\mathrm{[Fe/H]}=-4.25$, and $\mathrm{[C/Fe]}=-1.27$, although carbon remains poorly constrained.}. \texttt{SP} yielded $T_{\mathrm{eff}}=6427\pm122$\,K, $\log g=4.29\pm0.11$, and $\mathrm{[Fe/H]}=-4.86\pm1.33$ for Bright, and $T_{\mathrm{eff}}=6492\pm13$\,K, $\log g=4.68\pm0.06$, and $\mathrm{[Fe/H]}=-4.86\pm0.92$ for Dark\footnote{Uncertainties are derived from the diagonal of the covariance matrix, $\sigma_i=\sqrt{C_{ii}}$.}.
A dedicated \ferre re-analysis of the higher-$S/N$ Dark spectrum using a custom grid with carbon as a free parameter \citep{agu17I} decoupled C from metallicity to account for $G$-band (CH) absorption masking weak metal lines. We obtained $T_{\mathrm{eff}} = 6446 \pm 108$\,K, $\log g = 4.3 \pm 0.5$, $\mathrm{[Fe/H]} = -5.63 \pm 0.11$, and $\mathrm{[C/Fe]} = +4.9 \pm 0.15$, highlighting the importance of accounting for carbon enhancement when searching for ultra-metal-poor stars. Figure~\ref{fig:general} shows the flux-calibrated DESI$_{\mathrm{dark}}$ spectrum and its prominent CH G-band absorption, which motivated high-resolution follow-up. The J-PLUS photometry also shows a flux depression across the G-band region, independently supporting the strong carbon enhancement.

\subsection{GTC/OSIRIS Confirmation}\label{sec:osiris}
To confirm DESI\,1917's extreme nature, we analyzed the higher-S/N GTC/OSIRIS spectrum. Following \citet{agu17II, allende23}, we used \ferre with a grid of synthetic spectra computed from ATLAS9 model atmospheres, deriving $T_{\mathrm{eff}} = 6228 \pm 100$\,K, $\log g = 4.51 \pm 0.25$, $\mathrm{[Fe/H]} = -5.83 \pm 0.10$, and $\mathrm{[C/Fe]} = +4.77 \pm 0.20$. Uncertainties were estimated from the inverse curvature matrix \citep{agu17II}. These results agree within $1\sigma$ with DESI, and the best-fitting spectrum reproduces the
continuum and molecular features (Figure~\ref{fig:general}), providing the baseline for the high-resolution analysis.

\subsection{High-resolution analysis}
\subsubsection{Radial Velocity and Stellar Parameters}
Measurements from the \ion{Mg}{1}\,$b$ triplet confirm that DESI\,1917's radial velocity remains stable across all epochs. The 11 UVES radial-velocity measurements yield a mean $V_{\mathrm{helio}} = -137.75 \pm 1.40$~km~s$^{-1}$, consistent with the DESI values of $-136.26 \pm 1.87$ and $-133.97 \pm 2.97$~km~s$^{-1}$ (see Appendix~\ref{appendix:vrad} for detailed logs and details).

\begin{figure}[t]
\centering
\includegraphics[width=\columnwidth]{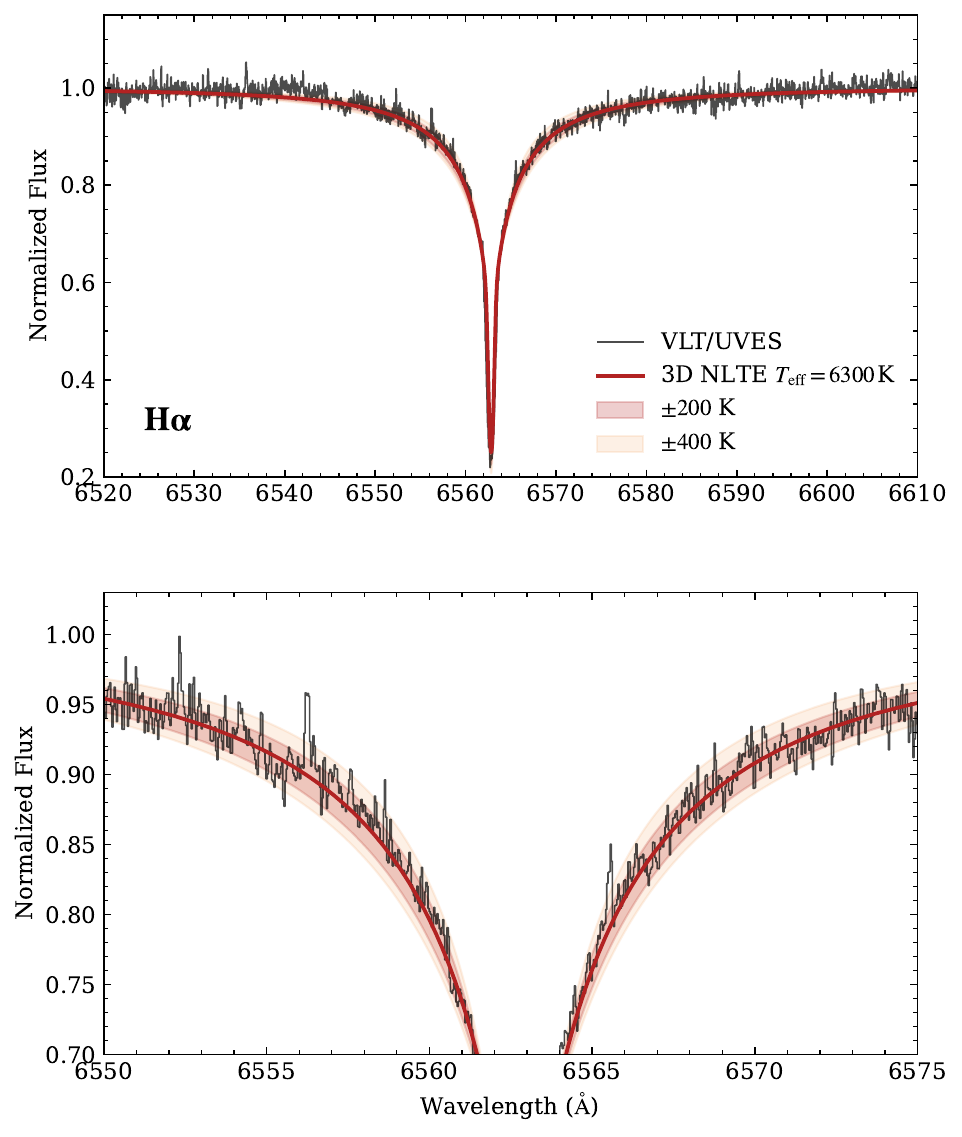}

\caption{\textit{Upper panel}: Comparison of theoretical 3D NLTE H$\alpha$ profiles for DESI\,1917 using the grid of \citet{amarsi18}. The observed UVES profile (black steps) is compared with the $T_{\rm eff}=6300$\,K template (red line), while the shaded regions indicate the ranges spanned by models within $\pm200$\,K and $\pm400$\,K of this value. \textit{Lower panel}: Zoom of the red wing of H$\alpha$, illustrating that the observed broadening is best matched by a template near $T_{\rm eff}\approx6300$\,K.}

\label{fig:halpha}
\end{figure}

{For the high-resolution abundance analysis, we adopted the atmospheric parameters derived from the GTC/OSIRIS spectroscopic analysis (Sec. \ref{sec:osiris}). We independently assessed their reliability using the VLT/UVES spectra and photometric estimates.} The effective temperature ($T_{\mathrm{eff}}$) was assessed from the pressure-sensitive wings of H$\alpha$ by template matching against the 3D non-local thermodynamic equilibrium (NLTE) synthetic grid of \citet{amarsi18}, which is required to account for hydrodynamical effects and departures from LTE at such extreme metallicities. The observed H$\alpha$ profile was normalized with an iterative low-order polynomial continuum fit after sigma clipping. As shown in Figure~\ref{fig:halpha}, the observed UVES wings are best matched by the 3D NLTE model at $T_{\mathrm{eff}} \approx 6300$\,K, while neighboring models provide a useful estimate of the acceptable temperature range.

For comparison, SDSS photometry ($g,r,i = 18.07,17.81,17.71 \pm 0.01$~mag), adopting $E(B-V)=0.051$ \citep[SFD98;][]{sche98}, yields $(B-V)_0=0.36$ and $(V-I)_0=0.585$ \citep{jordi06}. The \citet{casagrande10} relations at their metallicity floor ($\mathrm{[Fe/H]}=-3.5$) give $T_{\rm eff}=6602$ and $6302$~K, respectively, with $V-I$ being less metallicity-sensitive than $B-V$ (Sec.~\ref{app:teff_sdss}). Independently, Gaia and UKIDSS photometry gives $T_{\rm eff,NIR}\approx6380\pm77$~K using the \citet{mucciarelli21} dwarf calibration at its lowest metallicity (Sec.~\ref{app:teff_gaia}). {These independent estimates are moderately higher than the OSIRIS determination but remain reasonably consistent within the uncertainties. Given the agreement with the H$\alpha$ analysis ($T_{\rm eff}\approx6300$ K), and considering the limited applicability of photometric calibrations at such extremely low metallicities, we retain the spectroscopic OSIRIS temperature of $T_{\rm eff}=6228\pm100$\,K for the abundance analysis.}

The \ferre fit to the OSIRIS spectrum yields $\log g = 4.51 \pm 0.25$, consistent with independent fits to the DESI Bright ($\log g = 4.7$) and Dark ($\log g = 4.3$) spectra. As an independent check, the \citet{venn17} relation, adopting $M_\ast=0.6\,M_\odot$, $T_{\rm eff}=6228$\,K, $DM_0=13.24$ from \textit{rvdistnn} \citep{koposov24}, extinction-corrected $G=17.79$, and \citet{casagrande14} bolometric corrections, gives $\log g = 4.16 \pm 0.15$. {Since the lack of measurable \ion{Fe}{1} and \ion{Fe}{2} lines prevents enforcing ionization equilibrium, we retain the OSIRIS spectroscopic gravity of $\log g=4.51\pm0.25$, consistent with the adopted spectroscopic temperature scale and supported by the independent estimates. The atmospheric parameters of DESI\,1917 are consistent with a main-sequence star, possibly located near the main-sequence turnoff, given the uncertainties in surface gravity.}

From three of the strongest unresolved iron lines (\ion{Fe}{1}, 3820, 3859, 4045\,\AA), we derive an upper limit of $\mathrm{[Fe/H]} < -5.5$ (Fig.~\ref{fig:general}). A dedicated Markov chain Monte Carlo (MCMC) analysis of the full blue spectrum yields a conservative $3\sigma$ upper limit of $\mathrm{[Fe/H]} < -5.6$, while the posterior itself shows a preference for $\mathrm{[Fe/H]} \approx -6.08$ (Appendix~\ref{ape:mcmc_feh_c}). {Throughout this work, we use [Fe/H] $= -6.0$, motivated by the MCMC posterior, as a reference for expressing lower limits on [X/Fe] abundance ratios.}

The \citet{mash17} microturbulence calibration gives $\xi_t = 1.55 \pm 0.20$~\kms, propagating uncertainties in $T_{\rm eff}$, $\log g$, and [Fe/H], consistent with metal-poor F dwarfs \citep{barklem05}. Variations within this uncertainty have only a minor impact on the abundances. {We therefore adopt $T_{\rm eff}=6228\pm100$ K, $\log g=4.51\pm0.25$, and $\xi_t=1.55\pm0.20$ km s$^{-1}$, together with the reference metallicity $\mathrm{[Fe/H]}=-6.0$ for the abundance analysis.}

\subsubsection{Elemental abundances}
Chemical abundances and their uncertainties were determined by comparing the observed spectra with and interpolating between 1D-LTE synthetic profiles computed with different abundances using {\tt synple}\footnote{\url{https://github.com/callendeprieto/synple}}/{\tt SYNSPEC} and an {\tt ATLAS9} model atmosphere generated via {\tt mkk}\footnote{\url{https://github.com/callendeprieto/mkk-atlas9}}, which employs the {\tt ATLAS9} port by \citet{sbo05}. Abundances for detected species were obtained from best fits to the CH G-band, NH ($\sim3360$\,\AA), the \ion{O}{1} triplet ($7771$--$7775$\,\AA), \ion{Na}{1}~D, the \ion{Mg}{1} triplet, \ion{Al}{1}~3961\,\AA, \ion{Ca}{2}, \ion{Sr}{2}~4077\,\AA, and the \ion{Ba}{2}~4934\,\AA\ resonance line. The latter incorporates an explicit 13-component isotopic and hyperfine structure ($4934.029$--$4934.107$\,\AA) directly in the Kurucz-format line list \citep{Mashonkina1999,Curry2004}; contamination from blending is expected to be negligible at this extreme low metallicity (Table~\ref{table:master}, Fig.~\ref{fig:general}). 
{NLTE corrections were estimated using {\sc NLiTE}\footnote{\url{https://nlite.pythonanywhere.com/}} \citep{koutsouridou25}. For carbon, the empirical 3D--1D LTE correction from \citet{norris19} lowers the CH abundance by $\sim0.93$ dex. However, 1D NLTE calculations for metal-poor giants suggest positive CH corrections of up to $\sim0.2$ dex \citep{popa23}, potentially compensating part of this decrease, although their applicability to DESI\,1917 remains uncertain. Comparable corrections for NH and O are unavailable at such low metallicity.} For reference, NLTE corrections for \ion{Fe}{1}, \ion{Mg}{1}, \ion{Al}{1}, and \ion{Sr}{2},  computed at the lowest available grid metallicity ($[\mathrm{Fe/H}]=-4.0$), are listed in Table~\ref{table:master}.  In particular, the positive \ion{Fe}{1} correction would result in a slightly higher inferred iron abundance. The chemical abundance diagrams presented hereafter adopt LTE values. For undetected species, {$3\sigma$ upper limits} were set by the maximum abundance consistent with the absence of spectral features in diagnostic windows, yielding limits for Li, \ion{Si}{1}, \ion{Cr}{1}, \ion{Mn}{1}, \ion{Ni}{1}, \ion{Y}{2}, \ion{La}{2}, \ion{Ce}{2}, \ion{Eu}{2}, and \ion{Pb}{1} (Table~\ref{table:master}). A lower limit on $^{12}\mathrm{C}/^{13}\mathrm{C}$ was constrained from the $4217$--$4220$ and $4230$--$4238$\,\AA\ regions.

\begin{table*}
\centering
\begin{threeparttable}
\caption{Parameters and Chemical Abundances of \textbf{DESI\,1917}}
\label{table:master}
\footnotesize
\setlength{\tabcolsep}{2pt}
\begin{tabular*}{\textwidth}{@{\extracolsep{\fill}} lr lr lccccc }
\toprule
\multicolumn{2}{c}{\textbf{IDs}} &
\multicolumn{2}{c}{\textbf{Astrometry \& Photometry}} &
\multicolumn{6}{c}{\textbf{Chemical Abundances (LTE)}} \\
\cmidrule(r){1-2}
\cmidrule(lr){3-4}
\cmidrule(l){5-10}
Parameter & Value &
Parameter & Value &
Species & $\log \epsilon_{\odot}$ &
$A$(X)$\,\pm\,\sigma$ &
[X/H] & [X/Fe]\tnote{g} & $\Delta_{\text{corr}}$ \\
\cmidrule(r){1-2}
\cmidrule(lr){3-4}
\cmidrule(l){5-10}
DESI TARGETID & 39627960038196416 &
R.A. (deg) & 29.013759 &
Li & 1.05 & $<1.35$ & $<+0.30$ & \textendash & \dots \\
Gaia DR3 ID & 2567957269786646016 &
Dec. (deg) & 7.280556 &
C (CH) & 8.43 & $7.43 \pm 0.11$ & -1.00 & $>+5.00$ & $-0.93^{b}$ \\
Gaia RUWE & 1.008 &
$\pi$ (mas) & $0.423 \pm 0.124$ &
$^{12}\mathrm{C}/^{13}\mathrm{C}$ & 89 & $>20$ & \dots & \dots & \dots \\
\cmidrule(r){1-2}
\multicolumn{2}{c}{\textbf{Atmospheric Parameters}} &
$DM_0$ (mag) & $13.24 \pm 0.17$ &
N (NH) & 7.83 & $7.20 \pm 0.17$ & -0.63 & $>+5.37$ & \dots \\
\cmidrule(r){1-2}
$T_{\rm eff}$ (K) & $6228 \pm 100$ &
$\mu_{\alpha*}$ (mas/yr) & $11.814 \pm 0.122$ &
\ion{O}{1} & 8.69 & $7.53 \pm 0.29$ & -1.17 & $>+4.83$ & \dots \\
$\log g$ (dex) & $4.51 \pm 0.25$ &
$\mu_{\delta}$ (mas/yr) & $-4.141 \pm 0.104$ &
\ion{Na}{1} & 6.24 & $3.46 \pm 0.11$ & -2.79 & $>+3.21$ & \dots \\
$\mathrm{[Fe/H]}$ & $\lesssim -6.00$\tnote{a} &
$E(B-V)$ (SFD98) & 0.051 &
\ion{Mg}{1} & 7.60 & $4.47 \pm 0.13$ & -3.14 & $>+2.86$ & $+0.12^{c}$ \\
$\xi_t$ (km/s) & $1.55 \pm 0.20$ &
$G_{\rm Gaia}$ & 17.79 &
\ion{Al}{1} & 6.45 & $2.58 \pm 0.17$ & -3.88 & $>+2.12$ & $+0.41^{d}$ \\
$V_{\rm rad}$ (km/s) & $-137.7 \pm 1.4$ &
$G_{BP}$ / $G_{RP}$ & 18.05 / 17.39 &
\ion{Si}{1} & 7.51 & $<3.65$ & $<-3.87$ & \textendash & \dots \\
\cmidrule(r){1-2}
\multicolumn{2}{c}{\textbf{Orbital Parameters}} &
$u_{\rm SDSS}$ & $19.04 \pm 0.01$ &
\ion{Ca}{2} & 6.34 & $0.50 \pm 0.11$ & -5.85 & $>+0.16$ & \dots \\
\cmidrule(r){1-2}
Eccentricity ($e$) & $0.41^{+0.04}_{-0.05}$ &
$g_{\rm SDSS}$ & $18.07 \pm 0.01$ &
\ion{Sc}{2} & 3.15 & $-0.81 \pm 0.23$ & -3.96 & $>+2.04$ & \dots \\
$r_{\rm peri}$ (kpc) & $4.78^{+0.80}_{-0.56}$ &
$r_{\rm SDSS}$ & $17.81 \pm 0.01$ &
\ion{Ti}{2} & 4.95 & $0.62 \pm 0.11$ & -4.34 & $>+1.67$ & \dots \\
$r_{\rm apo}$ (kpc) & $11.35^{+0.31}_{-0.28}$ &
$i_{\rm SDSS}$ & $17.71 \pm 0.01$ &
\ion{Cr}{1} & 5.64 & $<1.37$ & $<-4.28$ & \textendash & \dots \\
$Z_{\rm max}$ (kpc) & $11.19^{+0.06}_{-0.11}$ &
$z_{\rm SDSS}$ & $17.66 \pm 0.01$ &
\ion{Mn}{1} & 5.43 & $<1.59$ & $<-3.85$ & \textendash & \dots \\
$E$ ($10^5$ km$^2$/s$^2$) & $-1.38^{+0.01}_{-0.01}$ &
$(B-V)_0$ / $(V-I)_0$ & 0.36 / 0.58 &
\ion{Fe}{1} & 7.50 & $<1.50$ & $\lesssim -6.00$ & \dots & $+0.16^{e}$ \\
$L_z$ ($10^3$ kpc km/s) & $0.25^{+0.22}_{-0.19}$ &
$u_{\rm JAVA}$ & 19.16 &
\ion{Ni}{1} & 6.22 & $<1.08$ & $<-5.15$ & \textendash & \dots \\
$|L|$ ($10^3$ kpc km/s) & $1.60^{+0.14}_{-0.10}$ &
$J0378$ & 18.60 &
\ion{Sr}{2} & 2.87 & $-0.57 \pm 0.13$ & -3.45 & $>+2.56$ & $+0.15^{f}$ \\
\cmidrule(r){1-2}
\multicolumn{2}{c}{\textbf{UKIDSS Photometry}} &
$J0395$ & 18.38 &
\ion{Y}{2} & 2.21 & $<-0.49$ & $<-2.71$ & \textendash & \dots \\
\cmidrule(r){1-2}
$J$ & $16.84 \pm 0.02$ &
$J0410$ & 18.27 &
\ion{Ba}{2} & 2.18 & $-0.61 \pm 0.15$ & -2.79 & $>+3.21$ & \dots \\
$H$ & $16.60 \pm 0.03$ &
$J0430$ & 18.34 &
\ion{La}{2} & 1.10 & $<-0.67$ & $<-1.78$ & \textendash & \dots \\
$K$ & $16.56 \pm 0.05$ &
$J0515$ & 18.11 &
\ion{Ce}{2} & 1.58 & $<0.68$ & $<-0.91$ & \textendash & \dots \\
& &
$J0660$ & 17.90 &
\ion{Eu}{2} & 0.52 & $<-0.87$ & $<-1.40$ & \textendash & \dots \\
& &
$J0861$ & 17.80 &
\ion{Pb}{1} & 1.75 & $<1.50$ & $<-0.25$ & \textendash & \dots \\
\bottomrule
\end{tabular*}
\begin{tablenotes}
\small
\item[a] The MCMC analysis yields a posterior mode at $\mathrm{[Fe/H]}=-6.08$, with a formal $3\sigma$ upper limit of $\mathrm{[Fe/H]}<-5.6$ (see Appendix C). The value of $-6.0$ is used as a reference motivated by the posterior distribution.
\item[] Abundance corrections adopted from:
$^{b}$ \citet{norris19}, 3D--1D LTE (CH),
$^{c}$ \citet{osorio16} (Mg),
$^{d}$ \citet{lind22} (Al),
$^{e}$ \citet{bergemann12} (Fe),
$^{f}$ \citet{mashonkina22} (Sr).
\item[g] Lower limits on [X/Fe] are derived adopting
$\mathrm{[Fe/H]}=-6.0$ as the reference iron abundance, consistent with the MCMC analysis.
\end{tablenotes}
\tablecomments{Solar abundances from \citet{asplund09}.}
\end{threeparttable}
\end{table*}

\section{Unraveling the nature of DESI\,1917}\label{sec:discussion}
The discovery of \object{DESI\,1917} reveals an unprecedented chemical signature at extremely low metallicity. While other stars in this metallicity regime have been explained by faint supernovae with mixing and fallback \citep{ume03,Nomoto2013,tom14}, aspherical Pop~III explosions \citep{ezzeddine19}, or dust-gas winnowing \citep{boni12}, none combines such extreme light-element and neutron-capture enhancements.

\subsection{Primordial nucleosynthesis: The cosmological lithium problem}
\label{sec:lithium}

The discrepancy between the constant lithium abundance in metal-poor dwarfs \citep[the lithium plateau;][]{spi82,reb88} and CMB predictions \citep{pitrou18} defines the cosmological lithium problem. For \object{DESI\,1917}, the non-detection of \ion{Li}{1}~$\lambda 6707.8$\,\text{\AA} yields $A(\mathrm{Li}) < 1.35$. {While some ultra-metal-poor stars, such as \object{J0023+0307}, retain lithium at near-plateau levels \citep[$A(\mathrm{Li}) \approx 2.02$;][]{agu19a}, others, such as \object{HE\,1327$-$2326}, exhibit severe lithium depletion despite having comparable effective temperatures \citep[$A(\mathrm{Li}) < 0.70$;][]{fre08}.} The significant lithium depletion in \object{DESI\,1917} suggests substantial destruction during its main-sequence evolution, which is not expected from standard stellar models at such extremely low iron abundances.
 However, its exceptionally high CNO abundances may have modified the stellar structure and internal mixing processes, potentially enhancing lithium depletion. Furthermore, if \object{DESI\,1917} experienced mass transfer from a former AGB companion, the accretion of Li-poor material could have further diluted its surface lithium abundance and triggered thermohaline mixing, leading to additional lithium destruction \citep{stancliffe09}.

\subsection{The light-element signature: An extreme CNO excess}

\begin{figure}
    \centering
    \includegraphics[width=0.94\columnwidth]{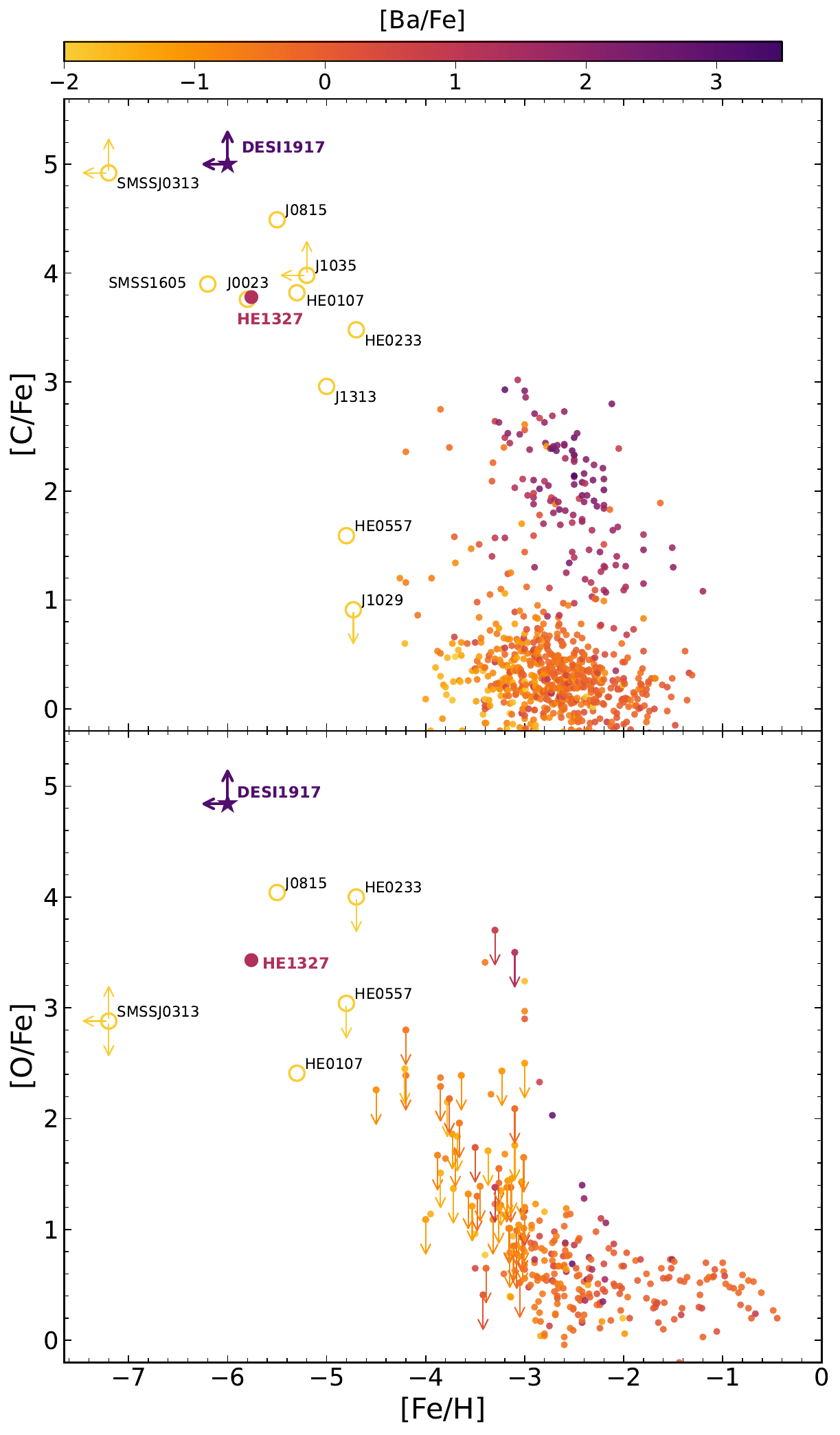}

    \vspace{-0.5em}

    \includegraphics[width=0.94\columnwidth]{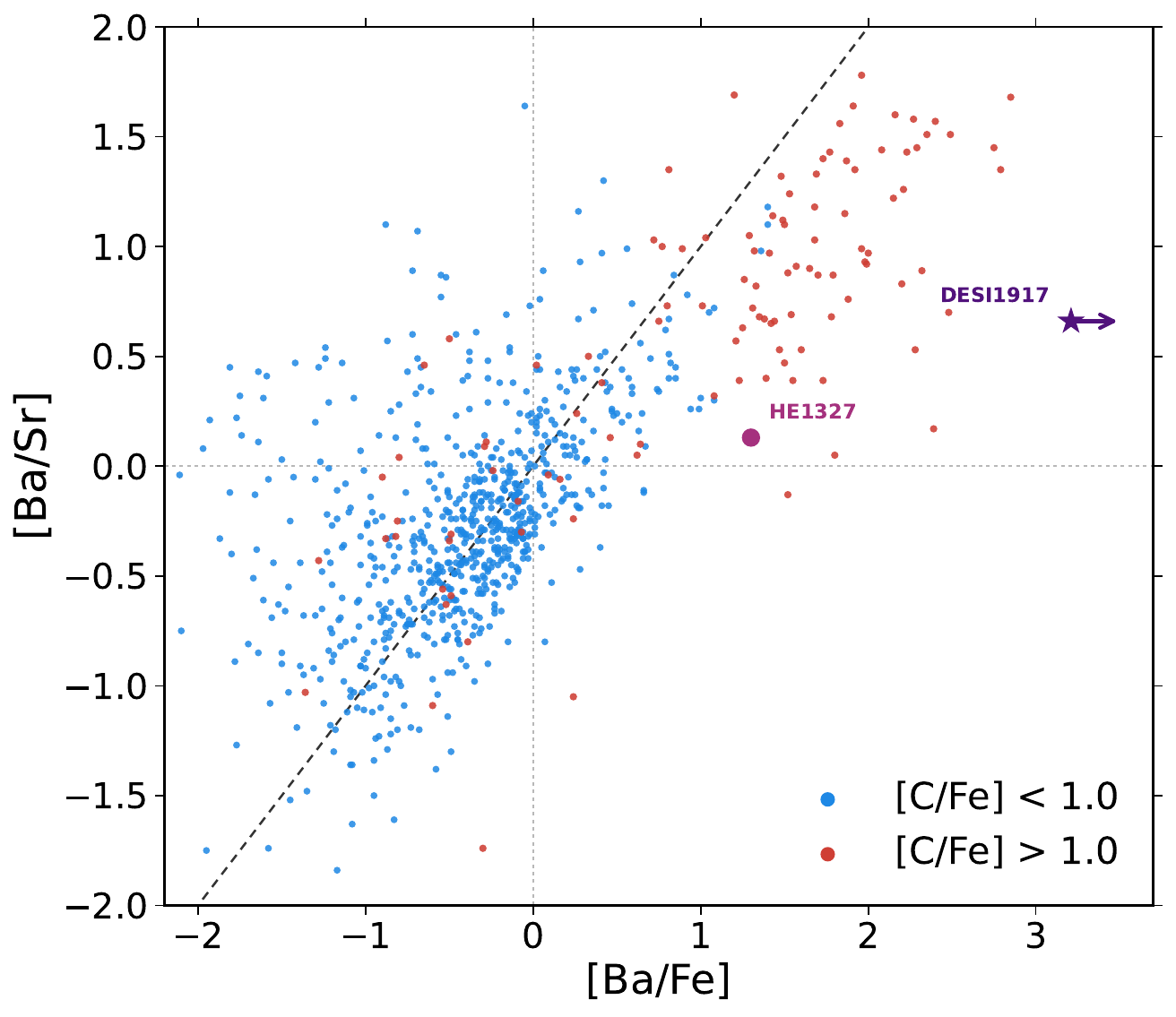}

    \vspace{-0.5em}

    \caption{{Top:} 1D-LTE [C/Fe] versus [Fe/H] for metal-poor stars from the updated JINAbase compilation, color-coded by [Ba/Fe]. {Middle:} same as the top panel, but for [O/Fe]. {Bottom}: [Ba/Sr] versus [Ba/Fe] for stars with measured Ba, Sr, Fe, and C abundances. DESI\,1917 and HE\,1327$-$2326 are highlighted in all panels using the abundances adopted in this work. In the bottom panel, the comparison sample is divided at [C/Fe] = 1.0.}
    \label{fig:chemistry}
\end{figure}

DESI\,1917 exhibits an extremely elevated CNO pattern ($\mathrm{[C/Fe]} > +5.0$, $\mathrm{[N/Fe]} > +5.37$, $\mathrm{[O/Fe]} > +4.83$), characteristic of second-generation stars formed out of gas imprinted with the signature of fallback in core-collapse SNe \citep[e.g.,][]{chris02, fre05, jon20}. In Fig.~\ref{fig:chemistry}, \object{DESI\,1917} occupies the apex of the carbon distribution alongside \object{SMSS\,J0313$-$6708}, over $1$\,dex above iron-poor objects like \object{HE\,0233$-$0343} and \object{J1313$-$0019}. Oxygen displays an even more extreme departure, sitting $\sim 1.5$\,dex higher than \object{HE\,1327$-$2326}. The estimated 3D--1D LTE carbon correction lowers $A$(C) by nearly 1\,dex, bringing DESI\,1917 closer to these stars, although it remains extremely carbon-enhanced. Applying this correction alone could bias the inferred C/N and C/O ratios, as comparable corrections for N and O are unavailable. We therefore retain LTE abundances for all comparisons.

The upper and middle panels of Fig. \ref{fig:chemistry} reveal a lack of stars at $\mathrm{[Fe/H]} \lesssim -4.5$ with simultaneously low C and O abundances, consistent with the role of these elements as important cooling agents facilitating the formation of low-mass stars \citep[e.g.,][]{brom03, sche12, chi19}. Both the carbon and the oxygen abundances for \object{DESI\,1917} are above the threshold, with an oxygen-to-iron ratio higher than in any other ultra-metal-poor star. Finally, although several ultra-metal-poor stars exhibit low carbon isotope ratios indicating internal evolutionary changes or companion mass transfer \citep{molaro23}, our lower limit of $^{12}\mathrm{C}/^{13}\mathrm{C} > 20$ remains non-discriminating, leaving potential CNO-cycle processing open \citep{spite06}. 

  Intriguingly, the CNO pattern of DESI\,1917 resembles that of the N/O-enhanced galaxies (NOEGs) uncovered by JWST at $z \gtrsim 4$.  With $\log({\rm N/O}) = -0.33$ ($\approx 0.5$\,dex above solar) at  $12+\log({\rm O/H}) = 7.53$, DESI\,1917 lies among the NOEGs compiled by  \citet{Ji2026}, e.g. close to GHZ2 at $z = 12.34$, although its C/O ratio  sits at the upper end of the NOEG range; \citet{Ji2026} link the  light-element anomalies of NOEGs to self-enriched proto-globular-cluster   environments. While this comparison mixes stellar 1D-LTE and nebular  abundances, and 3D/NLTE corrections for the CH and NH bands are still  lacking, it suggests that DESI\,1917 may have formed from gas enriched by  the same processes operating in these early, dense star-forming systems,  a connection we will explore in a forthcoming paper.

\subsection{The chemical footprint: Beyond a faint Pop\,III Supernova}
The full chemical signature of \object{DESI\,1917} (Fig.~\ref{fig:pattern}) systematically exceeds relative-to-iron abundances of other hyper-metal-poor stars. Its pattern closely matches \object{HE\,1327$-$2326} across three domains: the CNO region (peaking at N), the $\mathrm{Na}$--$\mathrm{Al}$ segment (similar to \object{HE\,0107$-$5240} and \object{J0815+4729}), and the iron peak from $\mathrm{Sc}$ to $\mathrm{Ni}$. Overall, the light-element distribution is consistent with enrichment by a faint Pop~III supernova, with \texttt{StarFit} favoring $27$--$50\,M_\odot$ progenitors.

Unlike the carbon-normal star \object{J1029+1729} or classical CEMP-{no} stars \citep[e.g.,][]{nor07, han14, fre15}, \object{DESI\,1917} exhibits extraordinarily high $\mathrm{Sr}$ and $\mathrm{Ba}$ levels ($\mathrm{[Sr/Fe]} > +2.56$, $\mathrm{[Ba/Fe]} > +3.21$). The only comparison star with neutron-capture detections, \object{HE\,1327$-$2326} ($\mathrm{[Sr/Fe]} = +1.27$, $\mathrm{[Ba/Fe]} = +1.3$; \citealt{fre08, molaro23}), shows no radial velocity variations \citep{aguado22} or $^{13}\mathrm{C}$ \citep{molaro23}, and its heavy elements can be reproduced by a $\sim 3\,M_{\odot}$ AGB donor \citep{gilpons25}.

While faint supernova models reproduce classical CEMP-{no} abundance patterns, they underpredict the heavy elements in \object{DESI\,1917} by orders of magnitude. Adding a neutron-capture component substantially improves the fit (Fig.~\ref{fig:pattern}, lower panel), suggesting an additional nucleosynthetic contribution, whose possible origins we discuss below.

\subsection{The heavy-element enigma: The origin of the neutron-capture excess}

\begin{figure}[]
    \centering
    \includegraphics[width=\columnwidth]{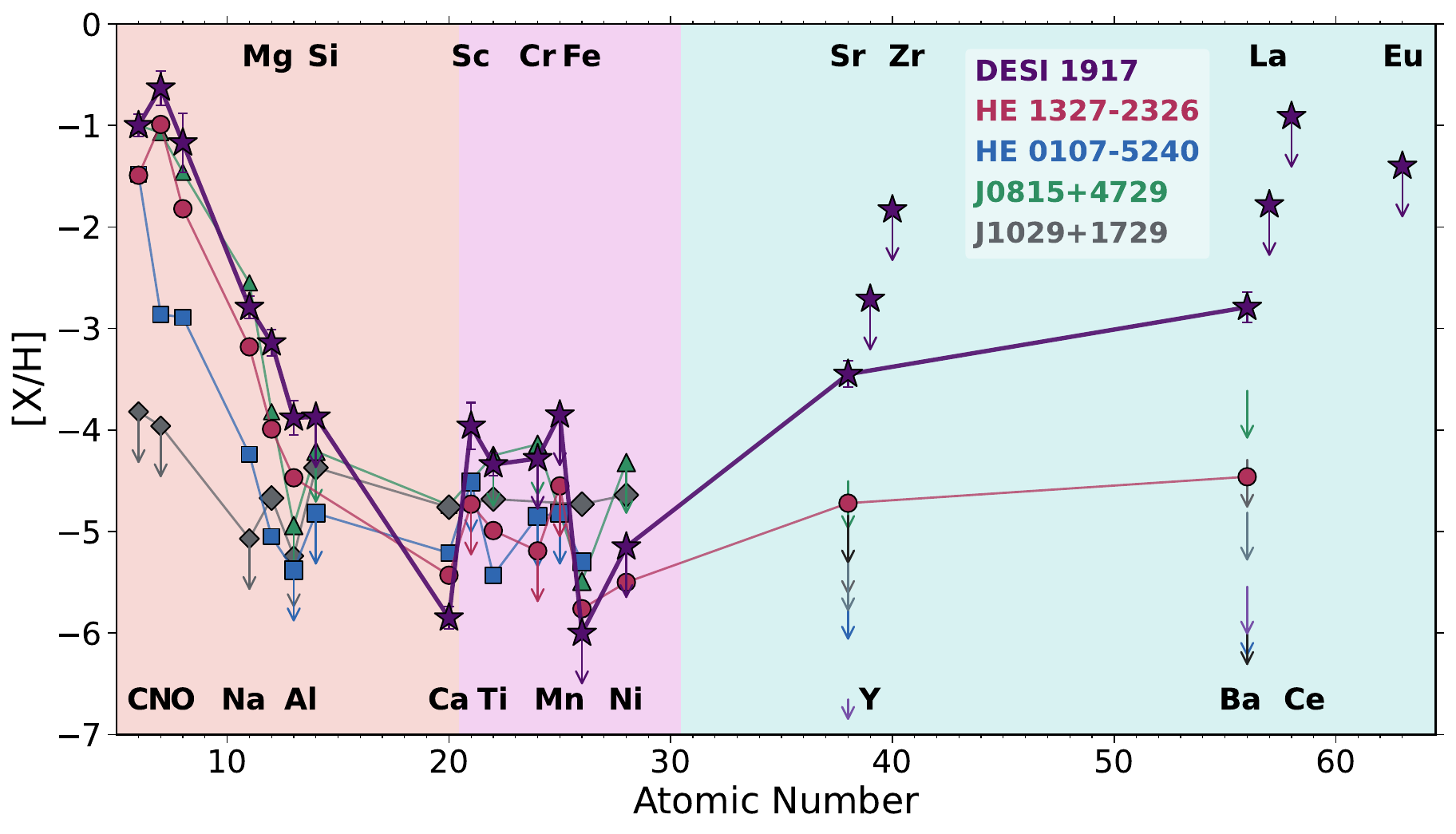}
    \includegraphics[width=\columnwidth]{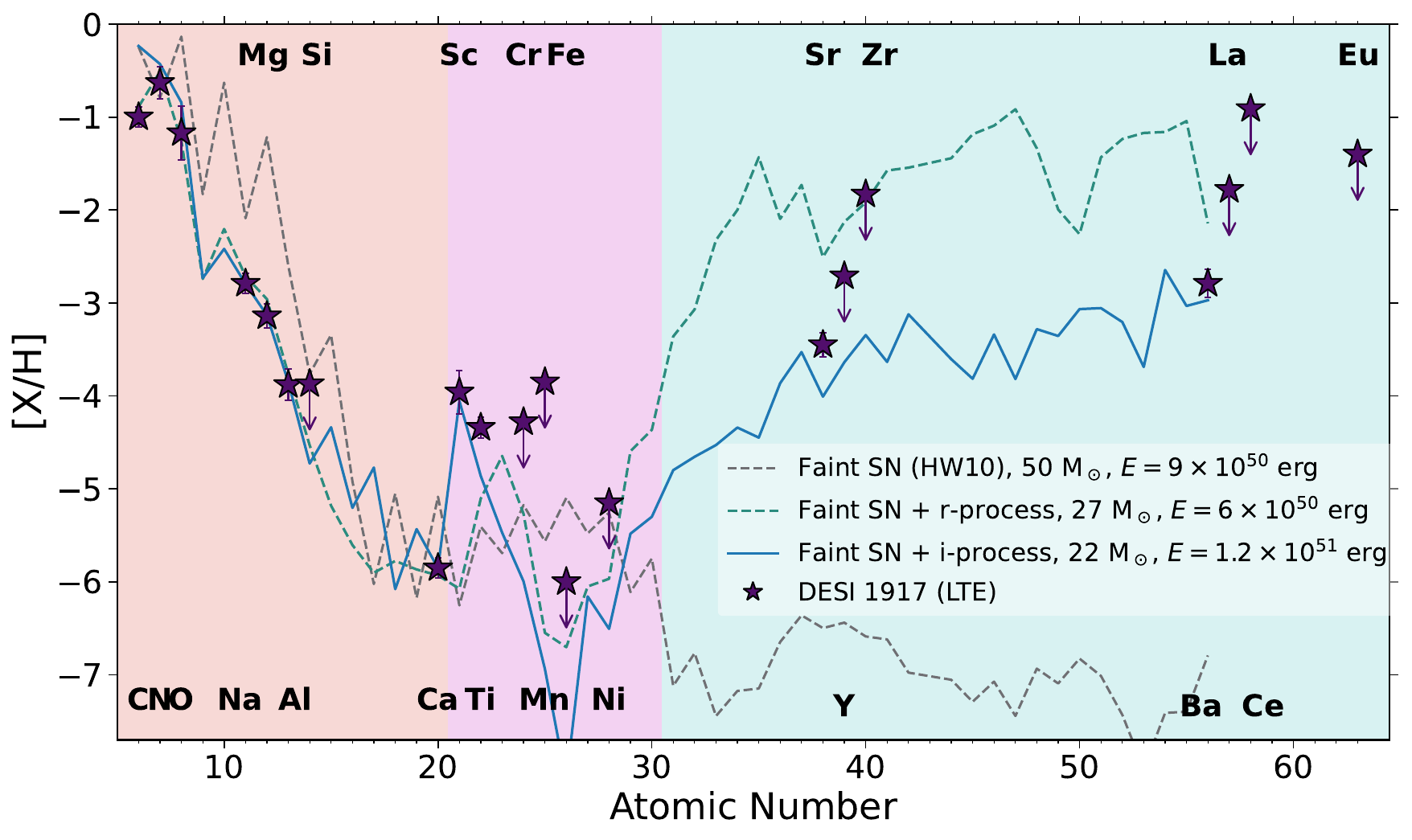}
\caption{{Top}: [X/H] versus atomic number for DESI\,1917 (purple star) and four ultra-metal-poor stars: HE~1327$-$2326 (magenta circle), HE~0107$-$5240 (blue square), J0815+4729 (green triangle), and J1029+1729 (gray diamond). Measurements and upper
limits are distinguished, with additional Sr and Ba upper limits for the comparison stars. {Lower}: 
DESI\,1917 abundances compared with the best single-component StarFit solutions and two-component models combining a Pop~III supernova \citep{HegerWoosley2010} with either an $r$-process component \citep{wu19} or an $i$-process model \citep[]{clarkson18}.}
    \label{fig:pattern}
\end{figure}

{The extreme neutron-capture abundances in \object{DESI\,1917} ($\mathrm{[Sr/Fe]}>+2.56$, $\mathrm{[Ba/Fe]}>+3.21$) cannot be reproduced by standard faint Pop~III supernova models alone. Including an additional $r$-process component from \citet{wu19} improves the agreement with the observed abundance pattern (Fig.~\ref{fig:pattern}, lower panel). Replacing this component with the $i$-process model of \citet{clarkson18,clarkson19} ($\tau \approx 8.75\,\mathrm{mbarn}^{-1}$) provides an even better fit. Interestingly, although this model predicts relatively low yields of elements beyond Fe, the extreme CNO abundances of \object{DESI\,1917} allow the fit to approach the observed Sr and Ba abundances. While this highlights the limitations of the available models, the improved agreement makes an $i$-process contribution an appealing possibility rather than a definitive identification.}

{Such an interpretation is physically motivated by proton-ingestion episodes during He-shell burning in massive Pop~III stars, which can activate the $i$-process ($N_n \sim 10^{11}$--$10^{15}\,\mathrm{cm}^{-3}$) \citep{banerjee18}. Nevertheless, an $r$-process contribution remains possible through different channels in early Galactic chemical evolution \citep{rizzuti25}, including core-collapse supernovae \citep{wanajo13} and neutron-star mergers \citep{kasen17}. A contribution from the standard $s$-process cannot be excluded either, since sufficiently high $\mathrm{[Ba/Sr]}$ ratios may arise under certain conditions in low-metallicity AGB models \citep[see also][A.~Karakas, priv. comm.]{campbell10}. However, the scarcity of iron seeds introduces substantial uncertainty into conventional seed-dependent $s$-process nucleosynthesis in nearly metal-free progenitors.}

{The observed $\mathrm{[Ba/Sr]}=+0.65$ does not uniquely distinguish among these processes. Moreover, the non-detection of \ion{Eu}{2} ($\mathrm{[Eu/H]}<-1.40$) provides only a weak constraint, while a future Eu measurement would be particularly valuable for testing an $r$-process origin. Additional measurements of neutron-capture elements, particularly Y, Zr, La, Ce, and Pb, would help identify the underlying nucleosynthetic mechanism.}

\subsection{The origin of DESI\,1917: Enrichment scenarios}

{The peculiar chemical composition of \object{DESI\,1917} may have been inherited from its natal gas or subsequently modified by binary mass transfer. In a single-progenitor scenario, a massive Pop~III star could have produced both light and neutron-capture elements through proton ingestion during He-shell burning  \citep{banerjee18,clarkson18}, followed by a faint supernova with extensive fallback. This would require the neutron-capture-rich material to be ejected while most of the Fe-rich material falls back onto the compact remnant.}

{Alternatively, the natal gas could have been enriched by multiple sources, such as a faint Pop~III supernova and a subsequent neutron-star merger. However, the delay before the merger and the subsequent cooling and mixing of its ejecta into star-forming gas could complicate the preservation of such an extremely low iron abundance. A different possibility is post-formation enrichment through mass transfer from a super-AGB companion undergoing proton ingestion \citep{jones16}. Although no significant radial-velocity variations have been detected, the available observations cannot exclude a long-period binary companion (see Appendix~\ref{appendix:vrad}).}

{Thus, an $i$-process contribution could be associated with either natal enrichment or subsequent binary mass transfer. Distinguishing among these scenarios will require further observations and self-consistent models of nucleosynthesis and supernova ejecta.}

\subsection{Galactic birthplace: An in situ relic of Aurora}\label{sub:kinematics_origin}

As detailed in Appendix~\ref{app:desi1917_orbit}, 5\,Gyr orbital integrations with \texttt{gala} \citep{price-whelan17}, adopting
\texttt{MilkyWayPotential2022}, place \object{DESI\,1917} on a well-constrained, moderately eccentric inner-halo orbit ($e=0.41$), with low orbital energy and small prograde angular momentum (Table~\ref{table:master}). These orbital properties are also consistent with the region associated with \textit{Aurora}, the primordial \textit{in situ} stellar population of the Milky Way identified by \citet{belokurov22}. Aurora represents the chaotic building blocks assembled prior to the Galactic disc and the Gaia-Sausage-Enceladus accretion \citep{belo18,Helmi2018}. Its low energy and compact orbit suggest that \object{DESI\,1917} is more likely associated with the ancient \textit{in situ} population than with an accreted dwarf galaxy, although an accreted origin cannot be excluded. {If confirmed, this dynamical association, together with the extremely low iron abundance and peculiar chemical pattern of DESI \,1917, would provide a valuable link between the early assembly of the Galaxy and the nucleosynthetic signatures of the first generations of stars.}

\section{Conclusions}
In this work, we have presented the discovery, atmospheric analysis, and detailed chemical characterization of \object{DESI\,1917}. Our main findings are summarized as follows:

(i) With no detected iron lines, \object{DESI\,1917} ranks among the most iron-poor stars known. Its extreme CNO overabundances place it at the apex of the CEMP distribution, pushing low-mass star formation cooling models into unconstrained parameter space.

(ii) The light-element abundance pattern (CNO, $\mathrm{Na}$--$\mathrm{Al}$, and the $\alpha$- and iron-peak region) is reasonably well reproduced by the yields of faint, low-energy Pop~III supernova models with progenitor masses of $\sim 22$--$50\,M_\odot$.

(iii) Single-component faint Pop~III supernova models cannot reproduce the extreme neutron-capture enrichment of \object{DESI\,1917}. {Models combining faint Pop\,III supernova yields with an additional neutron-capture contribution} suggest that an $i$-process origin is plausible, although $s$- and $r$-process origins remain possible. Such enrichment could arise either from mass transfer by a super-AGB companion or from proton ingestion in a massive Pop~III star, with subsequent enrichment of the natal gas.

(iv) Kinematically consistent with \textit{Aurora}, \object{DESI\,1917} may represent a relic of the early \textit{in situ} proto-Milky Way population, although an accreted origin cannot be excluded. High-resolution follow-up measuring $\text{Pb}$, $\text{Y/La}$, and $\text{Zr/Ce}$ will help discriminate among neutron-capture nucleosynthesis scenarios ($i$-, $s$-, or $r$-process), {while continued radial-velocity monitoring will investigate whether the star has a binary companion, helping to unravel the enrichment history of this ancient stellar {messenger}.}

\begin{acknowledgments}
We thank the referee for their kind and constructive report and helpful suggestions.

We warmly thank Amanda Karakas, Paolo Molaro, Piercarlo Bonifacio, Elisabetta Caffau, Antonio Cabrera, Ian Roederer, GuyChul Myeong, Stefania Salvadori, Asa Skúladóttir, Xianhao Ye, Junbo Zhang, Sara Vitali, Gabrielle Cescutti, Haining Li, Jianrong Shi, Linda Lombardo, and Julio Navarro for insightful discussions and helpful comments on the nature of this star.

Based on observations collected at the European Southern Observatory under ESO programme 114.27KE and at the Gran Telescopio Canarias (GTC) under programme GTC1-24GLP. We are deeply grateful to the staff of ESO and the GTC for their outstanding support, dedication, and expertise, which were essential to the success of this work.

This project has received funding from the European Research Council (ERC) under the European Union’s Horizon Europe research and innovation program (grant agreement No. 101221278, project OUTLIERS).

This work is part of grant CEX2025-001609-S, awarded to the Instituto de Astrofísica de Canarias under the Severo Ochoa Centre of Excellence program and funded by MICIU/AEI/10.13039/501100011033.

DA, CAP, ARP, RZ, JIGH \& RRL acknowledge financial support from the Spanish Ministry of Science, Innovation and Universities
(MICIU) grant PID2023-149982NB-I00.
DA also acknowledges financial support from the Spanish Ministry of Science and Innovation (MICINN) under the 2021 Ramón y Cajal program MICINN RYC2021-032609.
 SK acknowledges support from the Science \& Technology Facilities Council (STFC) grant ST/Y001001/1.
 RZ is supported by the Program of China Scholarship Council (Grant 202510740013).
 
 We used ChatGPT (OpenAI) for limited linguistic editing of the manuscript and Codex (OpenAI) for assistance with the formatting of Figure~1 and for the local installation and execution of \texttt{StarFit}. All scientific decisions, validation of the results, and final text were carried out and agreed upon by the authors.

This material is based upon work supported by the U.S. Department of Energy (DOE), Office of Science, Office of High-Energy Physics, under Contract No. DE–AC02–05CH11231, and by the National Energy Research Scientific Computing Center, a DOE Office of Science User Facility under the same contract. Additional support for DESI was provided by the U.S. National Science Foundation (NSF), Division of Astronomical Sciences under Contract No. AST-0950945 to the NSF’s National Optical-Infrared Astronomy Research Laboratory; the Science and Technology Facilities Council of the United Kingdom; the Gordon and Betty Moore Foundation; the Heising-Simons Foundation; the French Alternative Energies and Atomic Energy Commission (CEA); the Secretariat of Science, Humanities, Technology and Innovation (SECIHTI) of Mexico; the Ministry of Science, Innovation and Universities of Spain (MICIU/AEI/10.13039/501100011033), and by the DESI Member Institutions: \url{https://www.desi.lbl.gov/collaborating-institutions}. Any opinions, findings, and conclusions or recommendations expressed in this material are those of the author(s) and do not necessarily reflect the views of the U. S. National Science Foundation, the U. S. Department of Energy, or any of the listed funding agencies.

The authors are honored to be permitted to conduct scientific research on I'oligam Du'ag (Kitt Peak), a mountain with particular significance to the Tohono O’odham Nation.

D.A. would like to thank \textit{Roviajando} for her endless patience and for listening to countless stories about this extraordinary star throughout its journey from discovery to publication.

\begin{center}
\itshape
From the ashes of the first stars,\\
a whisper of the Universe remains.
\end{center}

\end{acknowledgments}
\facility{GTC (OSIRIS), VLT:Kueyen (UVES), Mayall (DESI)}
\section*{Data Availability}
The data underlying the figures presented in this work
will be publicly available on Zenodo upon publication:\dataset[doi:10.5281/zenodo.23362121]{https://doi.org/10.5281/zenodo.23362121}.
The VLT/UVES and GTC/OSIRIS spectra are available
from the corresponding author upon reasonable request.

\begin{contribution}
DA performed the GTC/OSIRIS and VLT/UVES data reduction and spectroscopic analysis, and led the writing of the manuscript. CA performed the DESI data analysis and selected targets for spectroscopic follow-up. SK refined the orbital parameters and carried out the RVS and RVJ analyses of the DESI spectra. RRL contributed to the design and coordination of the GTC follow-up program and to the scientific interpretation. JGH provided expertise in GTC/OSIRIS spectroscopy and chemical abundances of extremely metal-poor stars. RE contributed expertise in high-resolution spectroscopy and the interpretation of metal-poor stellar abundances. AB facilitated access to observations and contributed to the high-resolution follow-up strategy. MH, RZ, VB and ARP contributed to the scientific discussion and interpretation of the results. Several authors contributed to GTC and VLT observing proposals. The DESI Milky Way Survey group provided scientific feedback on the manuscript.
\end{contribution}

\software{
Astropy \citep{astropy13, astropy18, astropy22},
NumPy \citep{harris20},
Matplotlib \citep{hunter07},
FERRE \citep{alle06},
SYNSPEC \citep{hubeny17,hubeni21},
ATLAS9 \citep{kurucz93},
StarFit \citep{starfit_github}
}

\appendix
\section{Radial Velocity Stability and Binarity Constraints}\label{appendix:vrad}

\begin{figure}[ht!]
\centering
\includegraphics[width=8cm, angle=90]{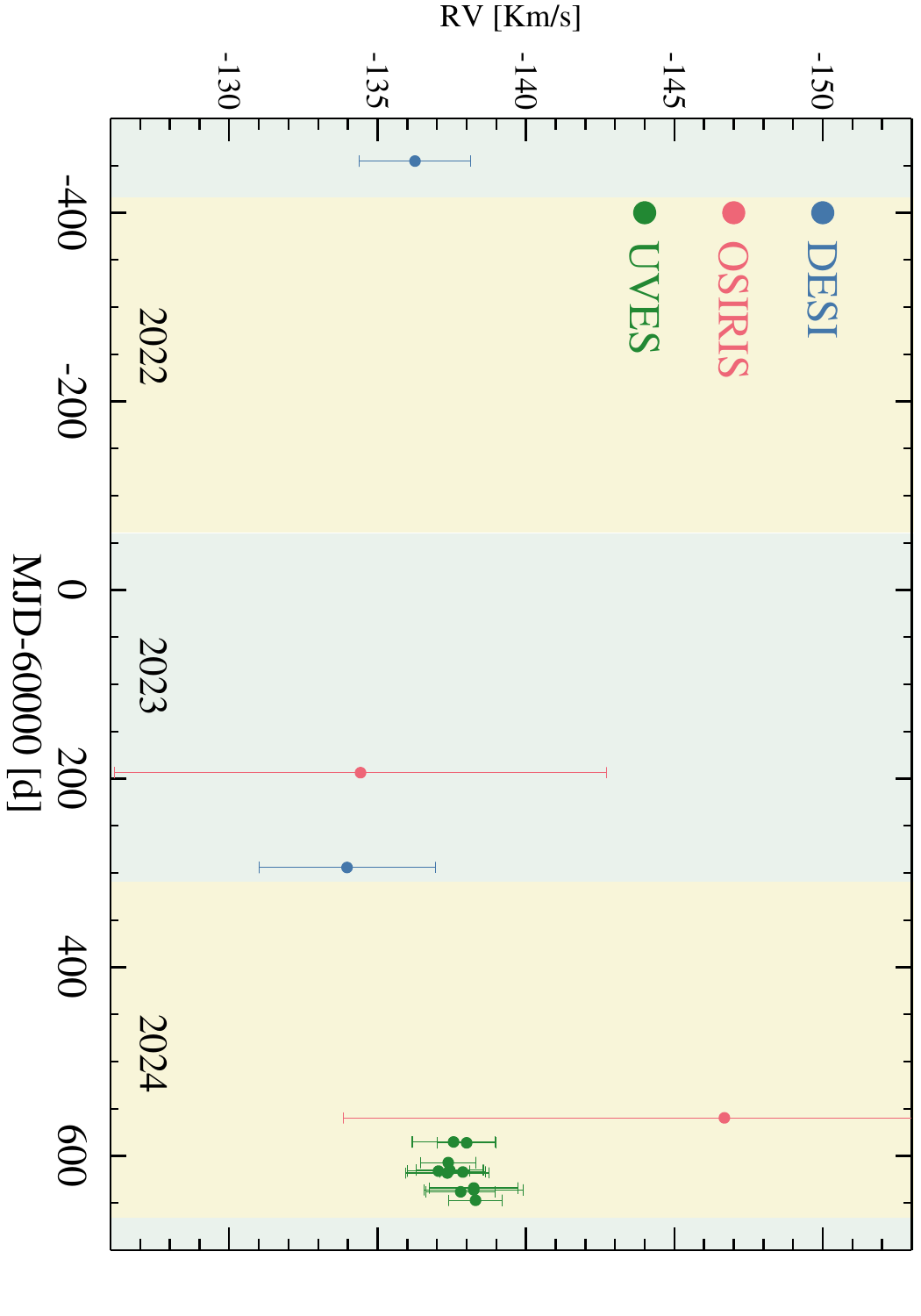}
\caption{Radial velocity measurements of DESI\,1917 as a function of time (MJD$-60000$). Data points correspond to DESI discovery spectra (blue circles), GTC/OSIRIS observations (red), and high-resolution VLT/UVES epochs (green). Shaded regions demarcate the distinct observing seasons. While the $62$-day UVES baseline exhibits a highly stable profile ($\sigma = 0.43\text{ km s}^{-1}$), the full multi-year baseline remains consistent with a constant velocity within $2\sigma$ uncertainties. Given the expected long periods and small semi-amplitudes of mass-transfer binaries, long-term binarity cannot be excluded without further high-resolution monitoring.
\label{fig:vrad}}
\end{figure}

Determining whether \object{DESI\,1917} is an isolated star or belongs to a binary system is key to evaluating potential mass-transfer scenarios responsible for its heavy-element enrichment (Sect.~\ref{sec:discussion}). To test for binarity, we evaluated the radial velocity (RV) time-series stability across a baseline spanning nearly three years ($\Delta t \sim 1102$~days; MJD $59545$--$60647$, See Fig. \ref{fig:vrad}). Table~\ref{tab:full_rv} presents the complete RV log, while Fig.~\ref{fig:vrad} illustrates the resulting velocity curve constructed from the DESI discovery spectra, GTC/OSIRIS confirmation, and high-resolution VLT/UVES observations. The individual RV measurements were derived using instrument-specific methodologies: the DESI values (Bright and Dark) were calculated via template matching using the official RVS pipeline \citep{koposov24}; the OSIRIS measurements represent the average of exposures within the same visit (typically over 2--3 days), cross-correlated against an empirical template of G64-12 \citep{agu17II}; and the UVES velocities were computed using both the blue (CH G-band) and green (Mg\,{\sc i} triplet) spectral regions, averaged per epoch to yield 11 distinct data points. The high-precision UVES dataset ($\mathrm{S/N} \sim 30$--$50$ at $5170$\,\AA) spans a $62$-day baseline and displays a remarkably flat velocity profile, with a weighted mean $V_{\mathrm{helio}} = -137.75 \pm 1.40\text{ km s}^{-1}$ and an intrinsic scatter of $\sigma = 0.43\text{ km s}^{-1}$. Incorporating the lower-resolution DESI and OSIRIS epochs extends the temporal baseline without revealing any statistically significant RV variations beyond the $2\sigma$ level.
However, the current observational baseline and precision are insufficient to rule out binarity. In low-metallicity stars enriched by mass transfer from an AGB or super-AGB primary, binary systems typically exhibit wide orbits ($P \sim 10^3$--$10^4$~days) and small RV semi-amplitudes ($K \lesssim 2\text{--}5\text{ km s}^{-1}$) \citep[e.g.,][]{han16I, arentsen19, aguado22}. Such subtle variations would remain undetected within our $62$-day high-resolution UVES window and fall well within the measurement uncertainties of the lower-resolution data. Therefore, while our measurements confirm short-term stability, long-period binarity cannot be excluded with the present dataset, highlighting the need for continued long-term high-resolution RV monitoring.

\begin{table}[h]
\centering
\caption{Log of Radial Velocity Measurements for DESI\,1917}
\label{tab:full_rv}
\begin{tabular}{llccc}
\hline
\hline
Instrument & MJD & RV & $\sigma_{\mathrm{RV}}$ \\
 &  (days) & (km s$^{-1}$) & (km s$^{-1}$) \\
\hline
DESI$_{dark}$ &  59545.2 & $-136.3$ & 1.9 \\
DESI$_{bright}$ &  60294.2 & $-134.0$ & 3.0 \\
\hline
OSIRIS &  60193.2 & $-140.7$ & 5.9 \\
OSIRIS &  60194.2 & $-128.2$ & 9.3 \\
OSIRIS &  60559.2 & $-151.6$ & 9.1 \\
OSIRIS &  60560.2 & $-141.8$ & 7.9 \\
\hline
UVES &  60585.2 & $-137.6$ & 1.4 \\
UVES &  60586.2 & $-138.0$ & 1.0 \\
UVES &  60607.1 & $-137.4$ & 0.9 \\
UVES &  60615.1 & $-137.4$ & 1.1 \\
UVES &  60616.2 & $-137.1$ & 1.1 \\
UVES &  60617.1 & $-137.9$ & 0.8 \\
UVES &  60618.2 & $-137.4$ & 1.4 \\
UVES &  60634.0 & $-138.2$ & 1.5 \\
UVES &  60636.0 & $-138.2$ & 1.7 \\
UVES &  60638.1 & $-137.8$ & 1.2 \\
UVES &  60647.1 & $-138.3$ & 0.9 \\
\hline
\end{tabular}
\end{table}

\section{Independent photometric effective temperature estimates }\label{app:teff_phot}
\subsection{SDSS}\label{app:teff_sdss}
As an independent check, we estimated a photometric $T_{\rm eff}$ from SDSS $griz$
photometry. The dereddened $(g-r)_0$ and $(r-i)_0$ colours were transformed into Johnson-Cousins
$(B-V)_0$ and $(V-I)_0$ using the metal-poor Population~II calibration of \citet{jordi06}, and we
then applied the colour--temperature relations of \citet{casagrande10}. Although these relations are formally tabulated down to $\mathrm{[Fe/H]}=-5.0$,
\citet{casagrande10} recommend adopting $\mathrm{[Fe/H]}=-3.5$ for more metal-poor stars, since their calibration sample does not extend below that value; we therefore evaluated them at $\mathrm{[Fe/H]}=-3.5$ rather than extrapolating directly to the spectroscopic
metallicity.

Using the SDSS photometry $g,r,i = 18.07, 17.81, 17.71 \pm 0.01$~mag and adopting
$E(B-V)=0.051$ (SFD98) with the \citet{schlafly11} SDSS coefficients
($A_g,A_r,A_i = 0.1648, 0.1165, 0.0866$), the dereddened colours are $(B-V)_0 = 0.3612$ and
$(V-I)_0 = 0.5852$, which yield $T_{\rm eff}(B-V)=6595$~K and $T_{\rm eff}(V-I)=6298$~K.
Propagating the photometric errors, an uncertainty of 0.01~mag in $E(B-V)$, and a metallicity
uncertainty of 0.2~dex around $\mathrm{[Fe/H]}=-3.5$, we obtain a combined (inverse-variance
weighted) estimate of $T_{\rm eff,phot}=6423\pm71$~K, {reasonably consistent within the uncertainties with the adopted spectroscopic temperature, $T_{\rm eff}=6228\pm100$~K.}

\subsection{Gaia}\label{app:teff_gaia}
As a second independent check of the adopted effective temperature, we estimated a photometric $T_{\rm eff}$ from Gaia and UKIDSS photometry. The UKIDSS/WFCAM $JHK$ magnitudes were first transformed onto the 2MASS system following \citet{hodgkin09}, and we then applied the Gaia EDR3 dwarf-star colour--temperature relations of \citet{mucciarelli21}, calibrated on IRFM temperatures from \citet{ghb09}. Since these relations are formally valid down to $\mathrm{[Fe/H]}\approx -4$, we evaluated them at $\mathrm{[Fe/H]}=-4.0$ rather than extrapolating directly to the spectroscopic metallicity.

Using the Gaia photometry listed in Table~\ref{table:master}, together with the UKIDSS measurements $J = 16.835 \pm 0.016$, $H = 16.599 \pm 0.033$, and $K = 16.556 \pm 0.045$, we obtained $J_{\rm 2MASS} = 16.854$, $H_{\rm 2MASS} = 16.577$, and $K_{s,\rm 2MASS} = 16.563$. Gaia magnitudes were dereddened following the iterative procedure of \citet{gaia2018}, and $K_s$ using the extinction coefficient of \citet{mccall04} ($A(K_s)/E(B-V)=0.350$); adopting $E(B-V)=0.051$, this yields $(G-K_s)_0 = 1.1067$, $(BP-K_s)_0 = 1.3325$, and $(RP-K_s)_0 = 0.7503$, which give $T_{\rm eff}(G-K_s)=6399$~K, $T_{\rm eff}(BP-K_s)=6423$~K, and $T_{\rm eff}(RP-K_s)=6263$~K. Propagating the photometric errors, an uncertainty of 0.01 mag in $E(B-V)$, and a metallicity uncertainty of 0.2 dex around $\mathrm{[Fe/H]}=-4.0$, we obtain a combined (inverse-variance weighted) estimate of $T_{\rm eff,phot}=6380\pm77$~K. This is consistent with the adopted spectroscopic temperature, $T_{\rm eff}=6228\pm100$~K, as well as with the SDSS-based estimate of Sect.~\ref{app:teff_sdss} ($T_{\rm eff,phot}=6423\pm71$~K), providing an independent, external consistency check on the adopted temperature scale.

\section{Bayesian metallicity determination}
\label{ape:mcmc_feh_c}

To determine the metallicity and absolute carbon abundance of DESI\,1917 in a homogeneous way, we carried out a joint MCMC analysis of [Fe/H] and $A$(C). We first computed a grid of synthetic spectra with {\tt synple}/{\tt SYNSPEC} based on tailored {\tt ATLAS9} model atmospheres. The grid spans metallicities from [Fe/H]$=-7.0$ to $-5.0$ in steps of 0.2\,dex, and carbon abundances from $A$(C)$=7.0$ to 9.0 in steps of 0.15\,dex. All other stellar parameters and elemental abundances were fixed to the adopted values given in Section~\ref{sec:analysis}. The synthetic spectra were then packaged in a {\tt FERRE}-readable format for interpolation during the fitting process. Uniform priors were assumed in both [Fe/H] and $A$(C) within the boundaries of this grid.

\begin{figure}
\centering
\includegraphics[width=12cm]{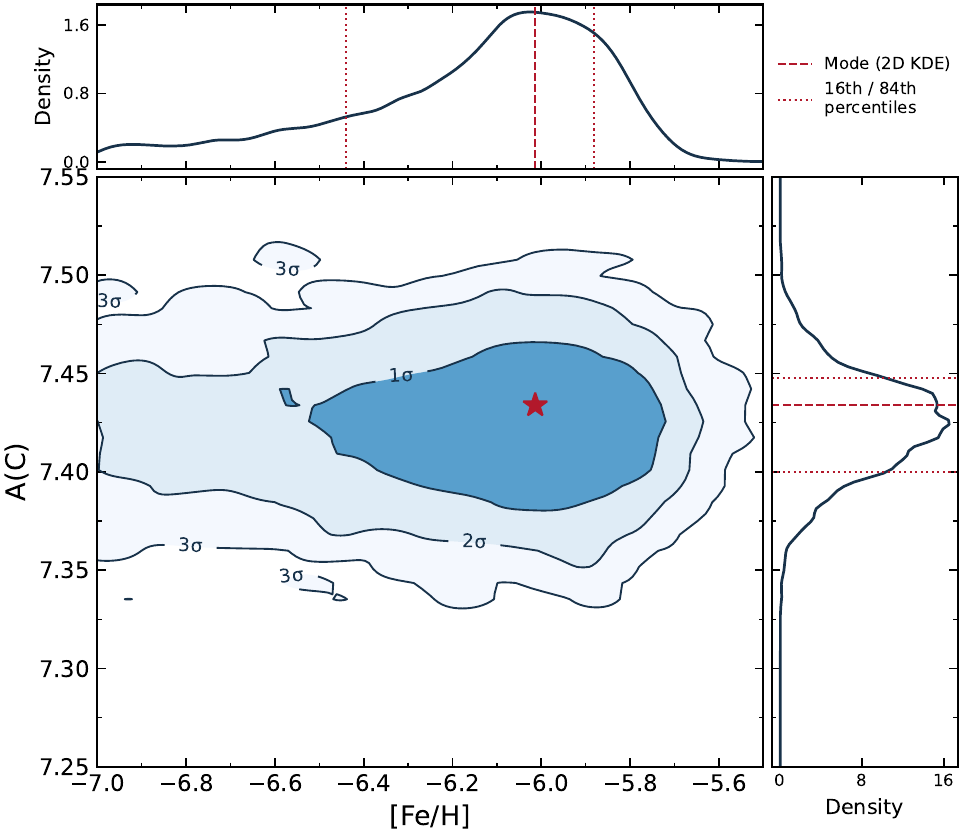}
\caption{Posterior probability density for [Fe/H] and $A$(C) derived from our MCMC analysis of DESI\,1917. Contours indicate the 1$\sigma$, 2$\sigma$, and 3$\sigma$ confidence regions. {The MCMC analysis yields $[\mathrm{Fe/H}] = -6.08^{+0.20}_{-0.36}$ and $A(\mathrm{C}) = 7.43^{+0.02}_{-0.03}$.}}
\label{fig:mcmc}
\end{figure}

The analysis was restricted to the wavelength range 3800--4300\,\AA, which contains numerous diagnostic features, including several Fe lines as well as carbon-sensitive CH absorption in the G-band region. A solar $^{12}$C/$^{13}$C ratio was adopted for the synthesis, with negligible impact on the derived carbon abundance. Before the fitting, both the observed UVES spectrum and the full set of synthetic spectra were normalised with a running mean filter using a 100-pixel window. This ensures that the comparison is driven by the relative depths and shapes of the spectral features, rather than by residual large-scale continuum structure. We then sampled the two-dimensional posterior distribution in [Fe/H] and $A$(C) with the MCMC scheme implemented in {\tt FERRE} \citep{vru09}, exploring simultaneously the two-dimensional parameter space defined by [Fe/H] and $A$(C). Ten independent chains of 5,000 experiments each were run following this methodology, discarding the first 500 points of every chain as burn-in. The resulting posterior probability distribution is shown in Figure~\ref{fig:mcmc}, where the contours enclose the 1$\sigma$, 2$\sigma$, and 3$\sigma$ confidence regions.

{From the marginalised posterior distributions, we obtain a posterior mode at $[\mathrm{Fe/H}] = -6.08$ and $A(\mathrm{C}) = 7.43^{+0.02}_{-0.03}$, while the corresponding $3\sigma$ upper limit is $[\mathrm{Fe/H}] < -5.6$. Since no individual Fe line is formally detected in the high-resolution spectrum, we do not interpret the posterior peak as a line-by-line detection of iron, but rather as the metallicity statistically preferred by the full-spectrum fit over the 3800--4300\,\AA\ region. We therefore conservatively report $[\mathrm{Fe/H}] < -5.6$ as the formal $3\sigma$ upper limit, while retaining $[\mathrm{Fe/H}] = -6.0$ as a reference value, motivated by the posterior distribution, for expressing the lower limits on [X/Fe] abundance ratios throughout the main text.}

\section{Orbital analysis of DESI\,1917}
\label{app:desi1917_orbit}
\begin{figure*}
    \centering
    \includegraphics[width=0.9\textwidth]{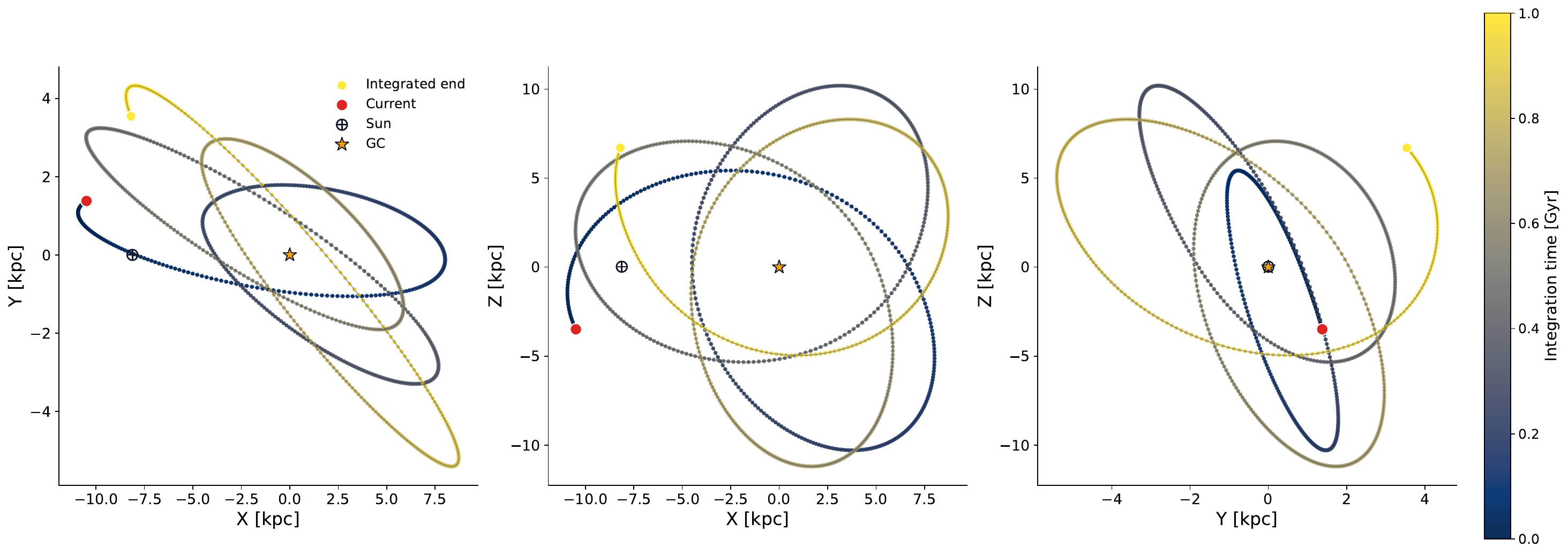}
    \caption{Representative orbit of DESI\,1917 integrated in \texttt{MilkyWayPotential2022}, shown in the $X$--$Y$, $X$--$Z$, and $Y$--$Z$ Galactocentric projections. The red circle marks the current position of the star, the yellow star marks the Galactic center, and the open black circle marks the Sun. The figure illustrates the global morphology of the orbit in a fixed Milky Way potential and is not intended to represent the full uncertainty envelope.}
    \label{fig:desi1917_orbit_xyz}
\end{figure*}

\begin{figure*}[ht!]
    \centering
    \includegraphics[width=17cm]{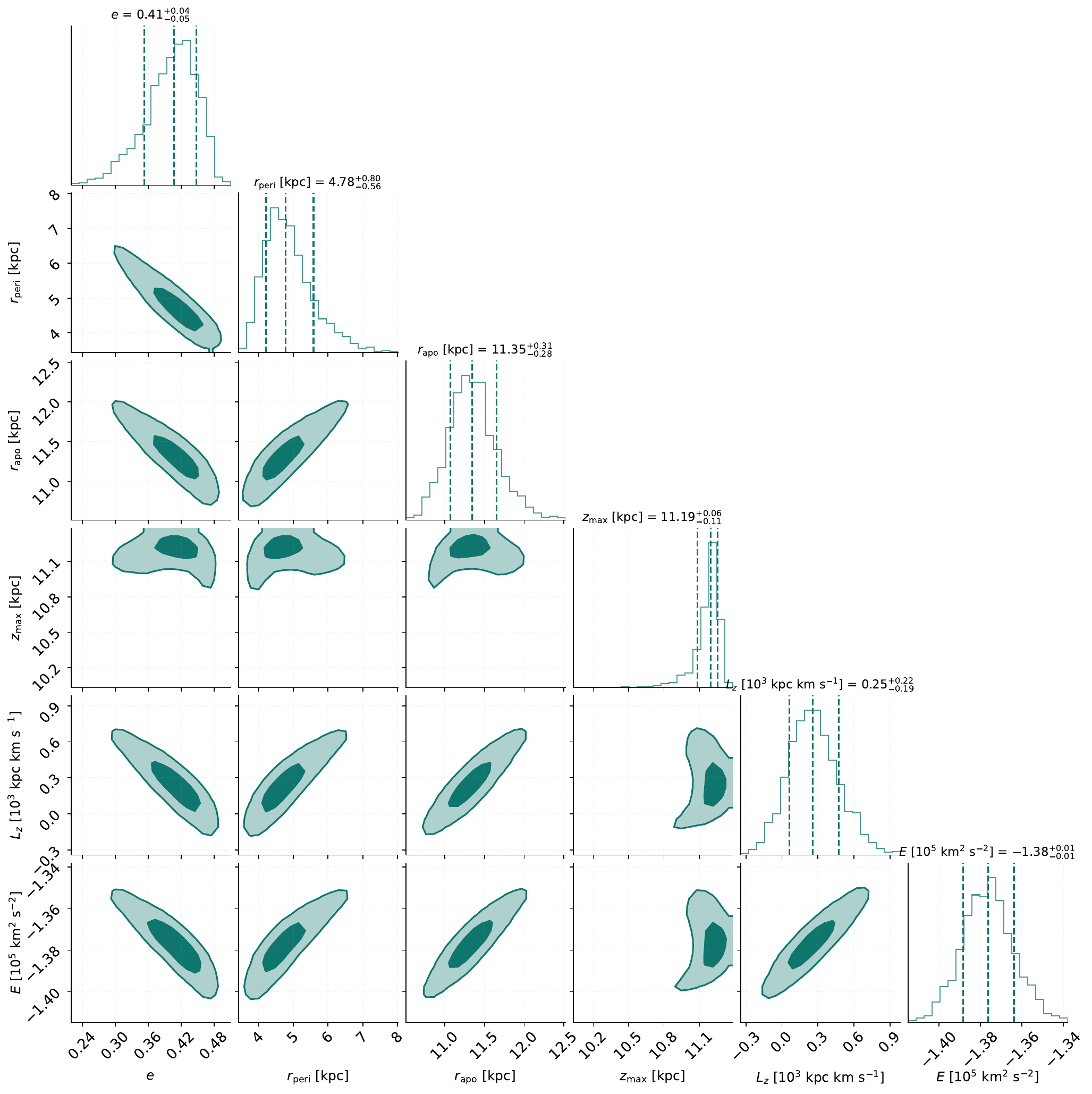}
    \caption{Corner diagram for DESI\,1917 showing the distributions of eccentricity, pericentre, apocentre, maximum vertical excursion, vertical angular momentum, and total orbital energy obtained from 2000 Monte Carlo realizations in the adopted static, axisymmetric Galactic potential. The orbital extrema and eccentricity were derived from integrations over 5\,Gyr, while the energy and angular momentum were evaluated at the initial phase-space coordinates. The diagonal panels show the marginalized one-dimensional distributions, with dashed lines marking the 16th, 50th, and 84th percentiles; the titles give the medians and the corresponding asymmetric uncertainties. The off-diagonal panels show smoothed joint distributions, with filled contours enclosing 39.3\% and 86.5\% of the probability.}

    \label{fig:desi1917_corner}
\end{figure*}

We derived the orbital properties of DESI\,1917 by propagating the observational uncertainties through 2000 Monte Carlo realizations in the static, axisymmetric Galactic potential \texttt{MilkyWayPotential2022}, as implemented in \texttt{gala} \citep{price-whelan17}. In this appendix we restrict the analysis to this individual star. The sky position was kept fixed, while the distance modulus ($\mu = 13.24 \pm 0.17$, derived in \citet{koposov24}), Gaia DR3 proper motions, and radial velocity were perturbed independently assuming Gaussian uncertainties; the transformation to the Galactocentric frame adopted the default \texttt{Astropy} solar parameters, namely $R_0 = 8.122\,\mathrm{kpc}$, $z_{\odot} = 20.8\,\mathrm{pc}$, and a solar Galactocentric velocity of $(U,V,W) = (12.9,245.6,7.78)\,\mathrm{km\,s^{-1}}$.
We used the distance modulus to maintain consistency with the approach applied to this star. For the radial velocity we adopted a Gaussian uncertainty of $1.4\,\mathrm{km\,s^{-1}}$, corresponding to the measurement uncertainty of the spectroscopic value used throughout this work.

For each Monte Carlo realization, the observables were transformed to the Galactocentric frame and the orbit was integrated forward for $5\,\mathrm{Gyr}$ using the adaptive DOPRI853 integrator \citep{hairer1993}, with relative and absolute tolerances of $10^{-10}$ and an output spacing of $0.5\,\mathrm{Myr}$. The output spacing is distinct from the adaptive internal integration timestep. From each realization we measured the pericentre ($r_{\rm peri}$) and apocentre ($r_{\rm apo}$) as the means of the interpolated local minima and maxima of the spherical Galactocentric radius, respectively. We calculated the eccentricity as $e=(r_{\rm apo}-r_{\rm peri})/(r_{\rm apo}+r_{\rm peri})$ and the maximum vertical excursion as $z_{\max}=\max|z|$. The specific orbital energy ($E$) and the vertical component of the specific angular momentum ($L_z$) were evaluated at the initial phase-space coordinates; both are conserved in the adopted potential.

We checked convergence using integrations of the same realizations over 1, 2, 5, and 10\,Gyr. Extending the integrations from 5 to 10\,Gyr changes the median pericentre, apocentre, and maximum vertical excursion by less than $0.007\,\mathrm{kpc}$, and the median eccentricity by less than $0.0006$. The changes in the 16th, 50th, and 84th percentiles remain below 0.15 times the corresponding half-width of the central 68\% interval, with the largest residual dependence on integration duration occurring for $z_{\max}$. The maximum relative energy error over 10\,Gyr was $3.3\times10^{-8}$ across the 2000 realizations. A further numerical check on 65 realizations spanning the pericentre distribution, using an output spacing of $0.25\,\mathrm{Myr}$ and tolerances of $10^{-12}$, yielded negligible changes compared with the observational uncertainties.

The resulting parameters for the adopted 5\,Gyr integrations, quoted as the median and uncertainties defined by the 16th and 84th percentiles of the Monte Carlo distributions, are: $e = 0.41^{+0.04}_{-0.05}$, $r_{\rm peri} = 4.78^{+0.80}_{-0.56}\,\mathrm{kpc}$, $r_{\rm apo} = 11.35^{+0.31}_{-0.28}\,\mathrm{kpc}$, $z_{\max} = 11.19^{+0.06}_{-0.11}\,\mathrm{kpc}$, $L_z = (0.25^{+0.22}_{-0.19})\times10^3\,\mathrm{kpc\,km\,s^{-1}}$, and $E = (-1.38^{+0.01}_{-0.01})\times10^5\,\mathrm{km^2\,s^{-2}}$. These uncertainties reflect the propagated observational errors and do not include uncertainties in the Galactic potential. The orbit shown in Figure~\ref{fig:desi1917_orbit_xyz} is a representative realization selected to have a distance value closest to the median of the Monte Carlo sample. Only its first 1\,Gyr is displayed to illustrate the overall orbit shape clearly.

Figure~\ref{fig:desi1917_orbit_xyz} shows the orbit of DESI\,1917 in the three standard Galactocentric projections. Figure~\ref{fig:desi1917_corner} shows the corresponding distributions of the derived orbital parameters. Together, these figures summarize both the large-scale orbital geometry and the covariance structure of the inferred dynamical quantities. These inferred dynamics, characterized by low orbital energy and compact spatial extent within the inner halo, provide the quantitative basis for the kinematic origin discussed in Sect.~\ref{sec:discussion}.

\bibliography{biblio}{}
\bibliographystyle{aasjournalv7}



\end{document}